\pdfoutput=1
\documentclass[runningheads]{llncs}
\usepackage[T1]{fontenc}
\usepackage{newtxtext}
\usepackage[varvw]{newtxmath}
\usepackage{graphicx}
\usepackage{amsmath}
\usepackage{booktabs}
\usepackage{multirow}
\usepackage{xcolor}
\usepackage{tikz}
\usetikzlibrary{positioning,fit,backgrounds,calc,arrows.meta}
\definecolor{vrblue}{HTML}{2F4BE3}
\definecolor{vrorange}{HTML}{F47230}
\definecolor{vraqua}{HTML}{00B894}
\definecolor{vrink}{HTML}{1B1F3B}
\definecolor{vrgrey}{HTML}{6B7080}
\usepackage{algorithm}
\usepackage{algpseudocode}
\usepackage[colorlinks,linkcolor=vrblue,citecolor=vrblue,urlcolor=vrblue]{hyperref}
\usepackage{cleveref}
\crefname{theorem}{Theorem}{Theorems}
\crefname{lemma}{Lemma}{Lemmas}
\crefname{proposition}{Proposition}{Propositions}
\crefname{corollary}{Corollary}{Corollaries}
\crefname{definition}{Definition}{Definitions}
\crefname{section}{Section}{Sections}
\crefname{appendix}{Appendix}{Appendices}
\crefname{table}{Table}{Tables}
\crefname{figure}{Fig.}{Figs.}
\crefname{algorithm}{Algorithm}{Algorithms}
\crefname{equation}{Eq.}{Eqs.}

\newcommand{\Qset}{\mathcal{Q}}
\newcommand{\Eset}{\mathcal{E}}
\newcommand{\Uset}{\mathcal{U}}
\newcommand{\E}{\mathbb{E}}
\newcommand{\Var}{\operatorname{Var}}
\newcommand{\diam}{\operatorname{diam}}
\newcommand{\R}{\mathbb{R}}
\newcommand{\mub}{\boldsymbol{\mu}}
\newcommand{\Xb}{\boldsymbol{X}}
\newcommand{\Yb}{\boldsymbol{Y}}
\newcommand{\norm}[1]{\lVert #1\rVert}
\newcommand{\symd}{\mathbin{\triangle}}
\newcommand{\eps}{\varepsilon}
\newcommand{\Fac}{\mathfrak{F}}
\newcommand{\hatD}{\widehat{D}}

\newcommand{\NumPhrasings}{378}

\newcommand{\NumOverrides}{21}
\newcommand{\NumCarIntents}{36}
\newcommand{\NumHotelIntents}{27}
\newcommand{\NumAnswers}{11{,}376}
\newcommand{\VocabCar}{517}
\newcommand{\EntPerAnsCar}{7.4}
\newcommand{\TauRefCar}{3.08}
\newcommand{\GroupsCar}{69}
\newcommand{\GroupMeanSizeCar}{3.1}
\newcommand{\GroupGeThreeCar}{51\%}
\newcommand{\VocabHotel}{546}
\newcommand{\EntPerAnsHotel}{8.1}
\newcommand{\TauRefHotel}{2.77}
\newcommand{\GroupsHotel}{46}
\newcommand{\GroupMeanSizeHotel}{3.5}
\newcommand{\GroupGeThreeHotel}{65\%}
\newcommand{\SpearCar}{-0.02}
\newcommand{\SpearMinCar}{-0.05}
\newcommand{\SpearMaxCar}{0.02}
\newcommand{\WithinViolCar}{26\%}
\newcommand{\BetweenEqCar}{3\%}
\newcommand{\RelCar}{0.95}
\newcommand{\WithinMedCar}{0.09}
\newcommand{\BetweenMedCar}{1.97}
\newcommand{\SpearHotel}{-0.12}
\newcommand{\SpearMinHotel}{-0.18}
\newcommand{\SpearMaxHotel}{-0.03}
\newcommand{\WithinViolHotel}{15\%}
\newcommand{\BetweenEqHotel}{1\%}
\newcommand{\RelHotel}{0.97}
\newcommand{\WithinMedHotel}{0.09}
\newcommand{\BetweenMedHotel}{2.72}

\newcommand{\MDAnsEpsCar}{0.29}
\newcommand{\ViolIntentCar}{53\%}
\newcommand{\VEIntentCar}{27\%}
\newcommand{\MDIntentCar}{0.46}

\newcommand{\VEWordGCar}{58\%}
\newcommand{\MDWordGCar}{2.77}
\newcommand{\ViolAnsKCar}{58\%}

\newcommand{\VERandGCar}{96\%}

\newcommand{\ViolHostCar}{39\%}
\newcommand{\VEHostCar}{16\%}
\newcommand{\MDHostCar}{0.26}

\newcommand{\FloorAnyCar}{41\%}
\newcommand{\FloorEngCar}{16\%}
\newcommand{\TransSameCar}{16\%}
\newcommand{\TransCrossCar}{40\%}

\newcommand{\MDAnsEpsHotel}{0.23}
\newcommand{\ViolIntentHotel}{53\%}
\newcommand{\VEIntentHotel}{20\%}
\newcommand{\MDIntentHotel}{0.35}

\newcommand{\VEWordGHotel}{59\%}
\newcommand{\MDWordGHotel}{2.73}
\newcommand{\ViolAnsKHotel}{62\%}

\newcommand{\VERandGHotel}{96\%}

\newcommand{\ViolHostHotel}{45\%}
\newcommand{\VEHostHotel}{13\%}
\newcommand{\MDHostHotel}{0.22}

\newcommand{\FloorAnyHotel}{32\%}
\newcommand{\FloorEngHotel}{12\%}
\newcommand{\TransSameHotel}{20\%}
\newcommand{\TransCrossHotel}{41\%}
\newcommand{\CeilSeries}{90}
\newcommand{\CeilSig}{52\%}
\newcommand{\CeilICC}{0.02}
\newcommand{\CeilICCLo}{0.00}
\newcommand{\CeilICCHi}{0.07}
\newcommand{\RstarOne}{4.8}
\newcommand{\RstarFive}{10.8}
\newcommand{\RstarTwenty}{21.6}
\newcommand{\MainICC}{0.02}
\newcommand{\MainSig}{45\%}
\newcommand{\MainSeries}{945}
\newcommand{\CeilSigICC}{0.10}

\newcommand{\RstarSigOne}{3.3}
\newcommand{\RstarSigFive}{7.5}
\newcommand{\RstarSigTwenty}{14.9}
\newcommand{\CeilFloorKOne}{15.6}

\newcommand{\CeilFloorKThree}{9.0}

\newcommand{\CeilFloorKFive}{7.0}

\newcommand{\FacetSplit}{F1, F2, F3, F4, F6, F8, H1, H2, H4}
\newcommand{\FacetTag}{F5, F7, H3}
\newcommand{\FacetNSplit}{9}
\newcommand{\HWGroupCar}{35.5}
\newcommand{\RepGroupCar}{0\%}
\newcommand{\HWLTwoCar}{8.4}
\newcommand{\RepLTwoCar}{30\%}
\newcommand{\HWLOneCar}{5.0}
\newcommand{\RepLOneCar}{92\%}
\newcommand{\HWRootCar}{2.5}
\newcommand{\RepRootCar}{100\%}
\newcommand{\HostsCar}{21}
\newcommand{\HWGroupHotel}{32.7}
\newcommand{\RepGroupHotel}{0\%}
\newcommand{\HWLTwoHotel}{8.7}
\newcommand{\RepLTwoHotel}{38\%}
\newcommand{\HWLOneHotel}{5.2}
\newcommand{\RepLOneHotel}{89\%}
\newcommand{\HWRootHotel}{2.3}
\newcommand{\RepRootHotel}{100\%}
\newcommand{\HostsHotel}{16}
\newcommand{\CutMonotone}{holds}
\newcommand{\StyleMostCentral}{S3}
\newcommand{\StyleLeastCentral}{S1}
\newcommand{\StyleMinMed}{0.09}
\newcommand{\StyleMaxMed}{0.15}
\newcommand{\CompN}{24}
\newcommand{\CompHome}{22}
\newcommand{\CompTThree}{1}
\newcommand{\CompSameLOne}{23}
\newcommand{\CompIntents}{4}

\newcommand{\CompHomeMin}{1.59}
\newcommand{\CompHomeMax}{5.55}
\newcommand{\CompHotelChainHome}{5.55}
\newcommand{\CompHotelChainNear}{5.50}

\begin{document}
\title{Query Trees: A Measurement Theory for\texorpdfstring{\\}{ } Auditing Brands in Generative Answers}
\titlerunning{Query Trees}
\author{Junwei Yu\inst{1}\orcidID{0009-0004-1657-3310} \and
Ruochen Xu\inst{2} \and
Zhichen Han\inst{2} \and
Mufeng Yang\inst{2}}
\authorrunning{J. Yu et al.}
\institute{The University of Tokyo, Tokyo, Japan\\
\email{yujw@satolab.itc.u-tokyo.ac.jp}
\and
UniConvo Inc.\\
\email{\{xu,kan.zhichen,yang\}@vereach.ai}}
\maketitle

\begin{abstract}
Brands are now audited by asking generative engines questions and counting which names the answers contain. Such audits lack a structure that says which questions to ask, which of them may be treated as the same question, and at which level of aggregation a number can be trusted. We propose the \emph{query tree} for this purpose: semantic business levels at the top, data-driven facet levels below them, and groups of interchangeable phrasings at the leaves. We also give its measurement theory. Phrasings are compared by the distance between their expected answer profiles. By an exact identity, this distance measures how much more two phrasings' answers disagree than reruns of one phrasing do, which yields a rerun-calibrated tolerance. A \emph{query group} is a set of phrasings within this tolerance on every monitored engine, hosted by one tree node and not mergeable with its siblings. We show that within a group every Lipschitz KPI agrees to within the tolerance and every sufficiently clear optimisation decision is the same, that complete linkage computes such groups while the minimum-cardinality version is NP-hard, and that three panel phrasings are needed to detect an off-intent one. The tree is a laminar family: placement is unique when edges are subsumptions and siblings exclusive, a phrasing that touches several topics is placed by the entity type it asks for because placing it in two branches biases every roll-up, orthogonal facets belong in tags, KPIs roll up without residual, repetitions cannot push a group's error below a between-phrasing floor, demand-weighted precision never decreases towards the root, and the value of a split equals the facet's dispersion, so splits are local. In \NumAnswers{} answers from three engines to \NumPhrasings{} Japanese phrasings in two domains, wording similarity does not predict answer distance, answer-defined groups violate the tolerance on unseen draws about as often per engine as a phrasing compared with itself, region is a tree level under stores and hotels but a tag under booking platforms, and only the root and most first-level nodes, not the groups, reach 10-point precision.
\keywords{generative engine optimisation \and LLM evaluation \and measurement \and taxonomies \and survey sampling}
\end{abstract}

\section{Introduction}\label{sec:intro}

When someone asks a generative engine which used-car site to trust or which hotel chain to book, the answer names brands. Firms now monitor these answers the way they once monitored search rankings, and a growing industry sells ``AI visibility'' dashboards. The engine is, in effect, a \emph{brand archive}: a store of associations between needs and names that can only be read by asking it questions. Every such reading depends on which questions are asked.

Current practice reads the archive through a handful of prompts, often asked once. Three facts make this fragile. First, answers vary between reruns of the same prompt and, more strongly, between paraphrases of the same need~\cite{sclar2024quantifying,mizrahi2024state}; a prompt is a noisy and possibly biased probe. Second, to act on the results, prompts must be grouped into units that one piece of content can address, but there is no definition of when two prompts are ``the same question''. Third, reports are wanted at many levels, from ``our visibility in used cars'' down to ``budget family cars in Osaka'', yet a fine-grained cell holds a few prompts whose estimates are mostly noise~\cite{bowyer2025clt}.

We propose the \emph{query tree} as the structure for reading this archive. Its upper levels are semantic and business-facing (the user's task, the type of entity the answer names). Facet levels below them exist only where the data say a facet changes the answers. Its leaves are \emph{query groups}: sets of phrasings that the engines answer alike, which are the units of optimisation. We develop the query tree together with a measurement theory. The key insight is a division of labour: \emph{the unit of optimisation is defined by the engine's answers; the unit of reporting is defined by sample size; a query tree is the laminar structure that reconciles the two.}

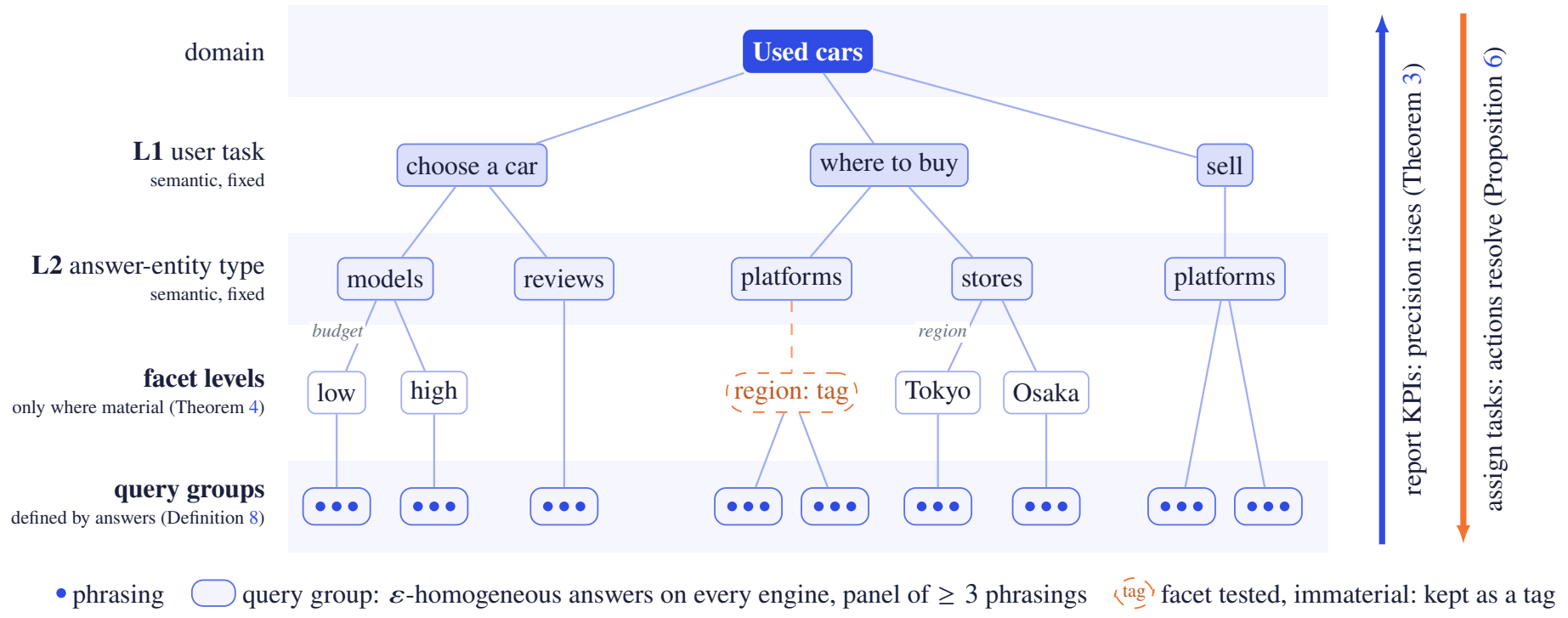
\begin{figure}[t]
\centering
\resizebox{\textwidth}{!}{\begin{tikzpicture}[
  font=\scriptsize,
  nd/.style={draw=vrblue!70, rounded corners=2pt, inner sep=2.4pt, minimum height=11pt, fill=white, text=vrink},
  rt/.style={nd, fill=vrblue, draw=vrblue, text=white, font=\scriptsize\bfseries},
  l1/.style={nd, fill=vrblue!18},
  l2/.style={nd, fill=vrblue!8},
  fc/.style={nd, draw=vrblue!45, fill=white},
  tag/.style={draw=vrorange, dashed, rounded corners=5pt, inner sep=2pt, text=vrorange!80!black, fill=white},
  grp/.style={draw=vrblue!80, rounded corners=3pt, fill=vrblue!6, minimum width=0.62cm, minimum height=0.34cm, inner sep=0pt},
  ph/.style={circle, fill=vrblue, inner sep=0.9pt},
  edge/.style={-, draw=vrblue!45, line width=0.5pt},
  elab/.style={font=\tiny\itshape, text=vrgrey, fill=white, inner sep=0.6pt},
  band/.style={fill=vrblue!4, draw=none},
  blab/.style={anchor=east, align=right, text=vrink, font=\scriptsize},
]
\foreach \y in {0,-2.1,-4.2} \fill[vrblue!5] (-0.35,\y-0.42) rectangle (9.25,\y+0.42);
\node[blab] at (-0.45,0)     {domain};
\node[blab] at (-0.45,-1.05) {\textbf{L1} user task\\[-1pt]{\tiny semantic, fixed}};
\node[blab] at (-0.45,-2.1)  {\textbf{L2} answer-entity type\\[-1pt]{\tiny semantic, fixed}};
\node[blab] at (-0.45,-3.15) {\textbf{facet levels}\\[-1pt]{\tiny only where material (\cref{thm:split})}};
\node[blab] at (-0.45,-4.2)  {\textbf{query groups}\\[-1pt]{\tiny defined by answers (\cref{def:qg})}};
\node[rt] (root) at (4.45,0) {Used cars};
\node[l1] (c) at (1.35,-1.05) {choose a car};
\node[l1] (b) at (5.2,-1.05)  {where to buy};
\node[l1] (s) at (8.3,-1.05)  {sell};
\node[l2] (m)  at (0.55,-2.1) {models};
\node[l2] (rv) at (2.2,-2.1)  {reviews};
\node[l2] (pl) at (4.3,-2.1)  {platforms};
\node[l2] (st) at (6.15,-2.1) {stores};
\node[l2] (sp) at (8.3,-2.1)  {platforms};
\node[fc] (lo) at (0.1,-3.15)  {low};
\node[fc] (hi) at (1.0,-3.15)  {high};
\node[tag] (tg) at (4.3,-3.15) {region: tag};
\node[fc] (tk) at (5.65,-3.15) {Tokyo};
\node[fc] (os) at (6.65,-3.15) {Osaka};
\foreach \a/\z in {root/c,root/b,root/s,c/m,c/rv,b/pl,b/st,s/sp} \draw[edge] (\a) -- (\z);
\draw[edge] (m) -- node[elab, pos=0.45, left=-1pt] {budget} (lo); \draw[edge] (m) -- (hi);
\draw[edge] (st) -- node[elab, pos=0.45, left=-1pt] {region} (tk); \draw[edge] (st) -- (os);
\draw[edge, dashed, draw=vrorange!70] (pl) -- (tg);
\newcommand{\G}[3]{\node[grp] (#1) at (#2,-4.2) {}; \foreach \dx in {-0.15,0,0.15} \node[ph] at (#2+\dx,-4.2) {}; \draw[edge] (#3) -- (#1);}
\G{g1}{0.1}{lo} \G{g2}{1.0}{hi} \G{g3}{2.2}{rv} \G{g4}{3.9}{tg} \G{g5}{4.7}{tg}
\G{g6}{5.65}{tk} \G{g7}{6.65}{os} \G{g8}{7.9}{sp} \G{g9}{8.7}{sp}
\draw[-{Latex[length=5pt]}, line width=1.6pt, vrblue] (9.75,-4.55) -- (9.75,0.35);
\node[rotate=90, font=\scriptsize, text=vrink] at (10.05,-2.1) {report KPIs: precision rises (\cref{thm:gradient})};
\draw[-{Latex[length=5pt]}, line width=1.6pt, vrorange] (10.5,0.35) -- (10.5,-4.55);
\node[rotate=90, font=\scriptsize, text=vrink] at (10.8,-2.1) {assign tasks: actions resolve (\cref{prop:action})};
\node[anchor=west, font=\scriptsize, text=vrink] at (-2.6,-5.0) {%
\tikz[baseline=-2.5pt]{\node[ph]{};}~phrasing\quad
\tikz[baseline=-2.5pt]{\node[grp, minimum width=0.4cm, minimum height=0.24cm]{};}~query group: $\eps$-homogeneous answers on every engine, panel of $\ge3$ phrasings\quad
\tikz[baseline=-2.5pt]{\node[tag, font=\tiny]{tag};}~facet tested, immaterial: kept as a tag};
\end{tikzpicture}}
\caption{The proposed query tree, illustrated on used cars with splits found in our data (\cref{sec:experiments}). The two upper levels are semantic and fixed across domains. A facet becomes a level only where it changes the answers materially: here budget under models and region under stores, while region under platforms stays a tag. The leaves are query groups, defined by the engines' answers. KPIs are reported where the sample allows (upwards); optimisation tasks are assigned to groups (downwards).}
\label{fig:teaser}
\end{figure}

\paragraph{Contributions.}
\begin{itemize}
\item \textbf{A definition of the query group} (\cref{sec:groups}). Phrasings are compared by the distance between their answer profiles, which is a kernel mean discrepancy and, by an exact identity, measures how much more two phrasings' answers disagree than reruns of one phrasing do (\cref{lem:rerun}). A query group is a set of phrasings within a rerun-calibrated tolerance, hosted by one tree node, and not mergeable with its siblings. Complete linkage computes such groups (\cref{prop:complete}); within a group every Lipschitz KPI agrees across members up to its Lipschitz constant times the tolerance, and every sufficiently clear optimisation decision is the same for all members (\cref{prop:interchange,prop:action}); at least three panel phrasings are needed to locate an off-intent one (\cref{prop:three}).
\item \textbf{Query trees as laminar families with estimation guarantees} (\cref{sec:tree,sec:estimation}). Placement at the deepest decidable node is unique when edges are subsumptions and siblings are exclusive (\cref{prop:partial}); orthogonal attributes are tags, because forcing them into levels multiplies nodes (\cref{prop:blowup}); multi-intent phrasings are placed by the entity type they ask for, because placing a phrasing in two branches biases every roll-up and is compatible with homogeneity only between nearly mergeable groups (\cref{prop:multi,prop:compound}). KPIs roll up without residual (\cref{thm:rollup}); repetitions cannot push a group's error below a between-phrasing floor (\cref{thm:ceiling}); demand-weighted precision never decreases towards the root (\cref{thm:gradient}); and the variance gain from a split equals the facet dispersion, so splits are local (\cref{thm:split}, \cref{cor:local}).
\item \textbf{Evidence from \NumAnswers{} real answers} (\cref{sec:experiments}) to \NumPhrasings{} designed Japanese phrasings in two domains from three engines. Wording similarity does not predict answer distance (rank correlation $\SpearCar$ and $\SpearHotel$). Per engine, answer-defined groups violate the tolerance on unseen draws about as often as a phrasing compared with itself; designer intents and wording clusters violate it more often. Facet levels are local: region is a level under stores and hotels and a tag under booking platforms. Groups are units of action, not of reporting: the root and \RepLOneCar{} (cars) and \RepLOneHotel{} (hotels) of first-level nodes reach 10-point precision, but no group does.
\end{itemize}

\section{Related Work}\label{sec:related}

\paragraph{Generative engine optimisation.} GEO studies how content changes a source's visibility in generative answers~\cite{aggarwal2024geo}; adversarial text can move a product into an LLM's recommendations~\cite{kumar2024manipulating}; generative search answers are often unsupported by their citations~\cite{liu2023verifiability}. These works fix a query set and study the content side. We study the query side: which phrasings to ask, how to group them, and at what level a result means something.

\paragraph{Prompt sensitivity and multi-prompt evaluation.} Small formatting changes swing LLM accuracy~\cite{sclar2024quantifying}, single-template benchmarks misrank models~\cite{mizrahi2024state}, and performance distributions across templates can be estimated efficiently~\cite{polo2024efficient}. Survey methodology has long known that wording changes answers~\cite{schuman1981}. These results motivate panels of phrasings; we add a criterion for which phrasings may share a panel (answer homogeneity) and a design that says how many.

\paragraph{Statistics of evaluations.} Clustered standard errors for related questions~\cite{miller2024errorbars} and the failure of CLT intervals on small evaluations~\cite{bowyer2025clt} inform our inference. Our ceiling and gradient theorems are two-stage and stratified sampling results~\cite{cochran1977,kish1965,neyman1934,dalenius1959} specialised to the case where the secondary units (answers) are free to repeat and the primary units (phrasings) are not.

\paragraph{Taxonomies of queries and intents.} Web queries have been organised by intent since~\cite{broder2002taxonomy}; LLMs can propose and apply intent taxonomies, provided they are validated externally~\cite{shah2023taxonomies,wan2024tnt}. Thesaurus standards fix which relations may form a hierarchy~\cite{iso25964,niso2005}, and facet analysis separates orthogonal attributes from hierarchy~\cite{ranganathan1967prolegomena}. Hierarchical classification supplies the non-mandatory-leaf view~\cite{silla2011survey}. Keyword clustering in search marketing groups keywords whose result pages overlap; our query groups are the analogue for generated answers, with a calibrated threshold and guarantees.

\section{Measurement Model}\label{sec:model}

\paragraph{Phrasings, engines, answers.}
Fix a domain (e.g., used cars in Japan). Let $\Qset$ be the finite population of \emph{phrasings} users type into generative engines, with demand weights $w:\Qset\to(0,1]$, $\sum_q w(q)=1$. Let $\Eset$ be the set of monitored engines. Asking engine $e$ phrasing $q$ returns a random answer $A\sim P_{e,q}$; repeated asks are independent draws.
Let $\Uset$ be the universe of named entities (brands, sites, stores, models, hotels), $|\Uset|=d$. An \emph{observation map} $\phi$ sends an answer to the indicator vector $\Xb=\phi(A)\in\{0,1\}^d$ of the entities it names. We write $|\Xb|$ for the number of entities named and $\Xb\symd\Yb$ for the set of entities named by exactly one of two answers.

\begin{definition}[Answer profile, rerun dispersion]\label{def:profile}
The \emph{answer profile} of $(e,q)$ is $\mub_{e,q}=\E[\Xb]\in[0,1]^d$: coordinate $u$ is the probability that the answer names entity $u$ (its \emph{visibility}). The \emph{rerun dispersion} is $\tau^2_{e,q}=\E\norm{\Xb-\mub_{e,q}}^2=\sum_{u}\mu_{e,q,u}(1-\mu_{e,q,u})$.
\end{definition}

A brand KPI is a functional $f:[0,1]^d\to\R$ of the profile, e.g., visibility $f(\mub)=\mu_u$, the expected number of brands from a competitor set $S$, $\sum_{u\in S}\mu_u$, or any Lipschitz combination of them. Everything a monitoring programme reports about an engine--phrasing pair is a property of $\mub_{e,q}$; this is the sense in which a generative engine acts as a \emph{brand archive} whose content is read out through phrasings.

\begin{definition}[Answer distance]\label{def:distance}
For phrasings $q,q'$ and engine $e$, $D_e(q,q')=\norm{\mub_{e,q}-\mub_{e,q'}}_2$. The \emph{engine-uniform} distance is $D(q,q')=\max_{e\in\Eset} D_e(q,q')$.
\end{definition}

$D_e$ is the maximum mean discrepancy between $P_{e,q}$ and $P_{e,q'}$ under the linear kernel $k(\Xb,\Yb)=\langle\Xb,\Yb\rangle$~\cite{gretton2012kernel}. It ignores higher moments of the answer distribution (e.g., which brands are co-mentioned); this is deliberate, because the KPIs above depend on $P_{e,q}$ only through $\mub_{e,q}$. A characteristic kernel can be substituted when joint-mention KPIs matter: the clustering results of \cref{sec:groups} carry over verbatim with $D_e$ replaced by the corresponding MMD, and the interchangeability bound then holds for KPIs of bounded norm in that kernel's reproducing kernel Hilbert space.

The next identity is what makes $D$ interpretable to practitioners: it measures how much more the answers to \emph{two} phrasings disagree than the answers to \emph{one} phrasing asked twice.

\begin{lemma}[Rerun calibration]\label{lem:rerun}
Let $\Xb,\Xb'\sim P_{e,q}$ and $\Yb,\Yb'\sim P_{e,q'}$ be independent. Then
$\E|\Xb\symd\Yb| = \tau^2_{e,q}+\tau^2_{e,q'}+D_e(q,q')^2$ and $\E|\Xb\symd\Xb'|=2\tau^2_{e,q}$. Hence
\begin{equation}\label{eq:kappa}
\kappa_e(q,q') \;:=\; \frac{\E|\Xb\symd\Yb|}{\tfrac12\left(\E|\Xb\symd\Xb'|+\E|\Yb\symd\Yb'|\right)} \;=\; 1+\frac{D_e(q,q')^2}{\bar\tau^2},\qquad \bar\tau^2=\tfrac12(\tau^2_{e,q}+\tau^2_{e,q'}).
\end{equation}
\end{lemma}

So $D_e(q,q')^2\le\eta\,\bar\tau^2$ says exactly that two phrasings' answers disagree, in expected number of differing entities, by at most a factor $1+\eta$ more than reruns of the same phrasing. Rerun noise is thus the natural unit for "the answers are almost the same". Proofs are in \cref{app:proofs}.

\begin{proposition}[Unbiased estimation]\label{prop:unbiased}
Let $\Xb_1,\dots,\Xb_r$ and $\Yb_1,\dots,\Yb_s$ ($r,s\ge2$) be independent draws for $(e,q)$ and $(e,q')$. Then
\[
\hatD^2=\tfrac{1}{r(r-1)}\sum_{i\ne i'}\langle\Xb_i,\Xb_{i'}\rangle+\tfrac{1}{s(s-1)}\sum_{j\ne j'}\langle\Yb_j,\Yb_{j'}\rangle-\tfrac{2}{rs}\sum_{i,j}\langle\Xb_i,\Yb_j\rangle
\]
is unbiased for $D_e(q,q')^2$, and $\hat\tau^2=\frac{1}{r-1}\sum_i\norm{\Xb_i-\bar\Xb}^2$ is unbiased for $\tau^2_{e,q}$.
\end{proposition}

$\hatD^2$ can be negative; it should not be truncated before averaging, or the bias returns.

\section{Query Trees}\label{sec:tree}

\begin{definition}[Query tree]\label{def:tree}
A \emph{query tree} over $\Qset$ is a rooted tree $T$ with a non-empty population $Q_v\subseteq\Qset$ at each node $v$ such that
(T1) $Q_{\mathrm{root}}=\Qset$;
(T2) $Q_c\subseteq Q_v$ for every child $c$ of $v$;
(T3) the populations of distinct children of the same node are disjoint;
(T4) distinct nodes have distinct populations.
The \emph{residual} of $v$ is $R_v=Q_v\setminus\bigcup_{c} Q_c$: the phrasings that stop at $v$. For a leaf, $R_v=Q_v$.
\end{definition}

Residuals make the tree \emph{non-mandatory leaf node}: a phrasing may legitimately stop at an internal node (``recommend a used car'' says nothing about budget), the setting known in hierarchical classification as non-mandatory leaf-node prediction~\cite{silla2011survey}.

\begin{proposition}[Query trees are laminar families]\label{prop:laminar}
The node populations of a query tree form a laminar family: any two are disjoint or nested. Conversely, every laminar family $\mathcal{L}$ of non-empty subsets of $\Qset$ with $\Qset\in\mathcal{L}$ is the family of node populations of exactly one query tree, in which the children of $Q$ are the maximal members of $\mathcal{L}$ properly contained in $Q$.
\end{proposition}

\begin{lemma}[Unique placement]\label{lem:placement}
For every phrasing $q$, the nodes whose population contains $q$ form a path from the root. Its last node $v^*(q)$ is the unique node with $q\in R_{v^*(q)}$; the residuals partition $\Qset$.
\end{lemma}

\Cref{lem:placement} is the formal content of the rule ``a phrasing is attached to the deepest node it can be assigned to, and to one node only''. In practice, nodes are defined by intension, not by listing phrasings, and the information about a phrasing is partial. The next result states the condition under which the rule is still well defined.

\begin{definition}[Valid edges]\label{def:valid}
Let each node $v$ carry a predicate $\pi_v$ over phrasings, with $Q_v=\{q:\pi_v(q)\}$. An edge $(v,c)$ is \emph{valid} if $\pi_c\Rightarrow\pi_v$ (subsumption: the child is a kind of, or a part of, the parent), and the children of $v$ are \emph{exclusive} if $\pi_c\wedge\pi_{c'}$ is unsatisfiable for $c\ne c'$.
\end{definition}

Subsumption is exactly the generic (is-a), partitive (part-of) and instance relations admitted by thesaurus standards~\cite{iso25964,niso2005}; ``a first-time buyer's question \emph{is a} car-choice question'' fails it, because the persona is orthogonal to the task.

\begin{proposition}[Placement under partial information]\label{prop:partial}
Suppose all edges are valid and all sibling sets exclusive. Let $I$ be any consistent body of information about a phrasing, and call $v$ \emph{decided} if $I\models\pi_v$. Then the decided nodes form a path from the root; in particular the deepest decided node is unique.
\end{proposition}

When an attribute does not respect the tree, it is a \emph{facet}~\cite{ranganathan1967prolegomena}: a partition of $\Qset$ that cuts across branches.

\begin{definition}[Facet]\label{def:facet}
A facet is a partition $\Fac=\{F_1,\dots,F_m\}$ of $\Qset$. It \emph{crosses} a set of nodes $V'$ if $\{Q_v:v\in V'\}\cup\Fac$ is not laminar.
\end{definition}

\begin{proposition}[Facets as levels multiply nodes]\label{prop:blowup}
Let $v_1,\dots,v_n$ ($n\ge2$) be nodes with pairwise disjoint populations, and let $\Fac$ ($m\ge2$) be a facet such that every $Q_{v_i}$ meets every $F_j$. Then (a) $\Fac$ crosses $\{v_1,\dots,v_n\}$, so no query tree contains all $Q_{v_i}$ and all $F_j$ as node populations; (b) a query tree that contains every $Q_{v_i}$ and every cell $Q_{v_i}\cap F_j$ as node populations has $nm$ such cells below the $v_i$, none of which equals any $F_j$: each facet value is scattered over $n$ disjoint subtrees.
\end{proposition}

Hence persona, branded vs.\ non-branded, funnel stage or region are \emph{tags} by default: as levels they multiply the number of leaves by $m$, divide every leaf's sample by $m$, and still do not yield a node for ``all first-time buyers''. A tag can be reported as a union of residual cells without any tree surgery. \Cref{sec:estimation} gives the condition under which a facet should nevertheless be promoted to a level, and shows that the condition is local to a node.

\paragraph{Multi-intent phrasings.} A real phrasing can touch several tasks at once: ``which site sells cheap used cars with a warranty'' mentions where to buy, price and warranty. Exclusivity (\cref{def:valid}) is therefore not an assumption about phrasings but a requirement on the predicates we choose, and the second level is chosen to meet it: $\pi_v$ is the type of entity the answer is asked to name, and a phrasing asks for one type even when its wording touches several topics. The example asks for sites, so it is placed under \emph{where to buy / platforms}. Its conditions (``cheap'', ``with a warranty'') are facet values, so they are tags by \cref{prop:blowup}. One of them becomes a level only if \cref{thm:split} says so. Two cases remain.
(i) A phrasing that asks for entities of two types (``recommend a model and where to buy it'') satisfies no single child predicate. It is a genuinely compound request. By \cref{prop:partial} it stops in the residual of the deepest node it does satisfy (an L1 node, or the root if it spans two tasks), and it is grouped there with other compound phrasings. If such phrasings carry enough demand, \cref{thm:split} decides whether they get a child node of their own.
(ii) A phrasing may belong to any number of tag views: its answers are collected once and analysed once per view. Tag views overlap, so they are reported as unions of residual cells and never summed into a parent.
What the tree does not allow is placing one phrasing under two siblings. \Cref{prop:multi} shows that this biases every roll-up, and \cref{prop:compound} shows that such a phrasing can be homogeneous with groups in both branches only if those groups are nearly mergeable anyway. \Cref{sec:experiments} checks the rule on phrasings of the kind in the example.

\section{Query Groups}\label{sec:groups}

A query tree says where a phrasing belongs; it does not say which phrasings can be optimised and measured together. That is the job of the leaves' content, the query groups. The defining property is about answers, not words.

\begin{definition}[$\eps$-homogeneity]\label{def:homog}
A set $G\subseteq\Qset$ is $\eps$-homogeneous over $\Eset$ if $\diam(G):=\max_{q,q'\in G}D(q,q')\le\eps$.
\end{definition}

Being within $\eps$ is not transitive: phrasings with profiles at $0,\eps,2\eps$ on a line are pairwise compatible only with their neighbours. Groups therefore cannot be defined as equivalence classes of a ``same answer'' relation; they must be defined as sets, and the definition must fix how a population is cut into them. Before doing so, we state what homogeneity buys.

\begin{proposition}[Interchangeability]\label{prop:interchange}
Let $G$ be $\eps$-homogeneous and $f$ an $L$-Lipschitz KPI ($\norm{\cdot}_2$). For every engine, any $q,q'\in G$ and any convex combination $\bar\mub$ of the profiles in $G$ (e.g., the demand-weighted group profile),
$|f(\mub_{q})-f(\mub_{q'})|\le L\eps$ and $|f(\mub_{q})-f(\bar\mub)|\le L\eps$. In particular every entity's visibility differs by at most $\eps$ across the group.
\end{proposition}

\begin{proposition}[Action consistency]\label{prop:action}
Let $\mathcal{A}$ be a finite set of optimisation actions with utilities $U(a,\mub)$ that are $L_U$-Lipschitz in $\mub$. If the best action $a^\star$ at a group's centroid $\bar\mub$ has margin $\gamma=U(a^\star,\bar\mub)-\max_{a\ne a^\star}U(a,\bar\mub)>2L_U\eps$, then $a^\star$ is the unique optimal action for every phrasing in the $\eps$-homogeneous group.
\end{proposition}

\Cref{prop:action} is the formal version of ``one leaf, one action'': a group is small enough that the engine treats its phrasings alike, so the practitioner can too.

\begin{proposition}[Variance bound]\label{prop:popoviciu}
If $G$ is $\eps$-homogeneous and $f$ is $L$-Lipschitz, the variance of $f(\mub_q)$ over $q\in G$, under any weighting, is at most $(L\eps)^2/4$.
\end{proposition}

\begin{definition}[Query-group partition]\label{def:qgp}
A partition $\mathcal{G}$ of a population $P\subseteq\Qset$ is a \emph{query-group partition at tolerance $\eps$} if (QG1) every cell is $\eps$-homogeneous and (QG2) no two cells can be merged: $\diam(A\cup B)>\eps$ for all distinct $A,B\in\mathcal{G}$.
\end{definition}

\begin{proposition}[Complete linkage realises \cref{def:qgp}]\label{prop:complete}
Agglomerative clustering of $P$ under $D$ with complete linkage, merging while the smallest linkage $\max_{a\in A,b\in B}D(a,b)$ is at most $\eps$, returns a query-group partition at tolerance $\eps$.
\end{proposition}

Query-group partitions exist (\cref{prop:complete}) but are not unique (the three points on a line admit $\{0,\eps\},\{2\eps\}$ and $\{0\},\{\eps,2\eps\}$). Asking for the \emph{fewest} groups is the clique-partition problem on the threshold graph $\{(q,q'):D(q,q')\le\eps\}$, which is NP-hard for general graphs~\cite{karp1972}. Every finite graph arises in this way: it is the intersection graph of unit balls in some Euclidean space~\cite{maehara1984}, so after translating and scaling the centres into $[0,1]^d$, they are profiles whose threshold graph at the scaled tolerance is that graph. Minimising the number of groups is therefore NP-hard; complete linkage gives a maximal, not minimum, solution, and is deterministic given $D$~\cite{mullner2011}.

\begin{definition}[Query group]\label{def:qg}
Fix a query tree $T$, engines $\Eset$, an observation map $\phi$ and a tolerance $\eps$. A \emph{query group} is a cell $G$ of a query-group partition of the residual $R_v$ of a node $v$ of $T$ (its \emph{host}). Thus a query group
\begin{enumerate}
\item[(i)] has a single host node, so all its phrasings share one root path (\cref{lem:placement});
\item[(ii)] is $\eps$-homogeneous on every monitored engine;
\item[(iii)] cannot be merged with another group of the same host without breaking (ii).
\end{enumerate}
It is observed through a \emph{panel} $S_G\subseteq G$ of $k_G\ge3$ phrasings, each asked $r$ times per engine. The tolerance is set in rerun units, $\eps^2=\eta\,\tau^2_{\mathrm{ref}}$ with $\tau^2_{\mathrm{ref}}$ the domain's median rerun dispersion, so that by \cref{lem:rerun} grouped phrasings disagree by at most about $(1+\eta)$ times as much as reruns.
\end{definition}

Groups are always formed \emph{within} a host's residual. This is what keeps semantics in charge of the upper tree and answers in charge of the leaves: two phrasings that the engine happens to answer alike but that belong to different tasks (say, ``best site to buy'' and ``best site to sell'') stay in different groups, because they will be reported under different business nodes.

Single placement is also what homogeneity asks for. A phrasing placed in two branches would have to join a group in each, and the triangle inequality limits when that is possible.

\begin{proposition}[Compound phrasings and homogeneity]\label{prop:compound}
If $q$ belongs to an $\eps$-homogeneous group $A$ and to an $\eps$-homogeneous group $B$, then $D(a,b)\le2\eps$ for all $a\in A$, $b\in B$; so $\diam(A\cup B)\le2\eps$ and $A,B$ fail (QG2) only by at most a factor of two. In particular, if some $a\in A$, $b\in B$ have $D(a,b)>2\eps$ on some engine, then no phrasing can be in both groups. If moreover $\mub_q=\lambda\mub_a+(1-\lambda)\mub_b$ is a mixture of two answer types, then $D(q,a)=(1-\lambda)D(a,b)$ and $D(q,b)=\lambda D(a,b)$, so $q$ is within $\eps$ of both only if $D(a,b)\le2\eps$.
\end{proposition}

So a compound phrasing either answers like one branch, and is placed there by its answer type, or it answers like neither, and is grouped with other compound phrasings in the residual of the nearest common ancestor. Membership in both is possible only between groups that are almost one group.

The lower bound on the panel size has a combinatorial reason, independent of variance.

\begin{proposition}[Three phrasings identify an outlier]\label{prop:three}
Let $S$ be a panel with $S\setminus\{o\}$ $\eps$-homogeneous and $D(o,q)>2\eps$ for some $q\in S$. Then $D(o,q')>\eps$ for every $q'\in S\setminus\{o\}$. If $|S|\ge3$, $o$ is the only member at distance $>\eps$ from all other members, hence identifiable; if $|S|=2$ the two members are indistinguishable.
\end{proposition}

With two phrasings a failed homogeneity check cannot say which phrasing is off-intent; with three it can. The upper end of the panel size is set by cost and the variance results of the next section.

\section{Estimation on the Tree}\label{sec:estimation}

Fix an engine and a scalar KPI that is linear in the profile; to keep notation light take visibility of one entity, $y_q=\mu_{q,u}$. Every result below holds coordinate-wise, hence for every linear KPI.

\paragraph{Node estimands.} For a set of phrasings $P$ with weight $W_P=\sum_{q\in P}w(q)$, let $\theta_P=W_P^{-1}\sum_{q\in P}w(q)\,y_q$, and $\theta_v=\theta_{Q_v}$.

\begin{theorem}[Roll-up coherence]\label{thm:rollup}
For every node $v$ with children $c$, $\theta_v=\sum_c \frac{W_{Q_c}}{W_{Q_v}}\theta_c+\frac{W_{R_v}}{W_{Q_v}}\theta_{R_v}$. Consequently, with demand weights held fixed between two measurement waves, $\Delta\theta_v=\sum_c \frac{W_{Q_c}}{W_{Q_v}}\Delta\theta_c+\frac{W_{R_v}}{W_{Q_v}}\Delta\theta_{R_v}$ exactly.
\end{theorem}

Business KPIs at the top are therefore weighted sums of execution KPIs at the bottom, and any movement at the top is attributed without residual to the branches that moved. Ratio KPIs ($\sum w a/\sum w b$, e.g.\ share of voice) roll up the same way with weights $W_{Q_c}\bar b_c/(W_{Q_v}\bar b_v)$.

\Cref{thm:rollup} rests on (T3), and it is (T3) that multiple placement gives up. The next result says what it costs. Let each $q\in Q_v$ carry memberships $m_c(q)\ge0$ in the children and the residual of $v$, with $M(q)=\sum_c m_c(q)$, and define each cell's estimand with weights $w(q)m_c(q)$: $W_c=\sum_q w(q)m_c(q)$, $\theta_c=W_c^{-1}\sum_q w(q)m_c(q)y_q$. A tree placement is the case $m_c(q)=\mathbf{1}[q\in c]$, $M\equiv1$.

\begin{proposition}[Multiple placement biases roll-up]\label{prop:multi}
(a) The share-weighted roll-up $\tilde\theta_v=\sum_c W_c\theta_c/\sum_c W_c$ equals the node estimand computed with weights $w(q)M(q)$. Hence $\tilde\theta_v=\theta_v$ for every KPI $y$ if and only if $M$ is constant on $Q_v$ (assuming $w>0$).
(b) If a set $C\subset Q_v$ of compound phrasings, with weight share $\alpha=W_C/W_{Q_v}$, is placed in two cells ($M=2$ on $C$, $M=1$ elsewhere), then $\tilde\theta_v-\theta_v=\frac{\alpha}{1+\alpha}(\theta_C-\theta_v)$. The same bias enters every change $\Delta\tilde\theta_v$, so movements at the top are attributed partly twice.
(c) Fractional placement with $M\equiv1$ (for instance $m=\tfrac12,\tfrac12$) keeps \cref{thm:rollup} exact.
\end{proposition}

The bias appears at every node that contains both cells, that is, at their nearest common ancestor and above. These are the business-level nodes where KPIs are reported. Fractional placement (c) repairs the roll-up but not the groups: a phrasing with weight $\tfrac12$ in a group still has to be homogeneous with it (\cref{prop:compound}). For this reason we keep single placement and use tags for the second reading.

\paragraph{Design.} Each query group $G$ is a stratum. From $G$ (size $N_G$) a panel of $k_G$ phrasings is drawn without replacement and each is asked $r$ times. Let $\bar y_G$ be the panel mean of the observed visibility rates. Write $S^2_{B,G}$ for the variance of $y_q$ over $G$ (divisor $N_G-1$) and $\sigma^2_{W,G}$ for the mean over $G$ of the per-draw variance $y_q(1-y_q)$.

\begin{theorem}[Repetition ceiling]\label{thm:ceiling}
$\Var(\bar y_G)=\left(1-\frac{k_G}{N_G}\right)\frac{S^2_{B,G}}{k_G}+\frac{\sigma^2_{W,G}}{k_G\,r}$. Hence:
(a) for fixed $k_G$, no number of repetitions brings the variance below $(1-k_G/N_G)S^2_{B,G}/k_G$;
(b) if $G$ is $\eps$-homogeneous, $\Var(\bar y_G)\le\frac{\eps^2}{4k_G}+\frac{1}{4k_G r}$;
(c) with cost $c_1$ per panel phrasing and $c_2$ per answer, the cost-optimal number of repetitions (ignoring the finite-population factor) is $r^\star=\sqrt{(c_1/c_2)\,\sigma^2_{W,G}/S^2_{B,G}}$;
(d) for $N_G\to\infty$, $\Var(\bar y_G)=\frac{S^2_{B,G}+\sigma^2_{W,G}}{k_G r}\bigl[1+(r-1)\rho_G\bigr]$ with intraclass correlation $\rho_G=S^2_{B,G}/(S^2_{B,G}+\sigma^2_{W,G})$.
\end{theorem}

Part (a) is why monitoring with one phrasing asked many times fails: the error that remains is about \emph{which} phrasing was chosen, and only more phrasings remove it. Part (d) is the design effect of clustered evaluation~\cite{kish1965,miller2024errorbars}; draws are clustered within phrasings, so the effective sample size of $k_G r$ answers is at most $k_G/\rho_G$.

\paragraph{Node estimators.} The stratified estimator of a node is $\hat\theta_v=\sum_{G\subseteq Q_v}a_G\bar y_G$ with $a_G=W_G/W_{Q_v}$ over the groups hosted in $v$'s subtree; panels are independent, so $\Var(\hat\theta_v)=\sum_G a_G^2\Var(\bar y_G)$.

\begin{theorem}[Precision gradient]\label{thm:gradient}
(a) For every node $v$, $\Var(\hat\theta_v)=\sum_c a_c^2\Var(\hat\theta_c)\le\sum_c a_c\Var(\hat\theta_c)$, where $c$ ranges over the children and the residual of $v$ and $a_c$ are their weight shares; the inequality is strict whenever two of them have positive weight and variance.
(b) For a \emph{cut} $C$ (a set of nodes whose subtrees partition the groups) let $V(C)=\sum_{v\in C}W_{Q_v}\Var(\hat\theta_v)$. Replacing a node of $C$ by its children and residual never decreases $V$; hence the demand-weighted variance is non-increasing on every sequence of cuts from the groups to the root.
(c) A parent can be less precise than its most precise child.
(d) Under proportional allocation ($k_G\propto W_G$) with $\Var(\bar y_G)=V/k_G$ for a common $V$, $\Var(\hat\theta_v)\propto 1/W_{Q_v}$, which is non-increasing along every leaf-to-root path.
\end{theorem}

\Cref{thm:gradient} turns the design principle ``upper levels are for the business, lower levels for execution'' into two facts. Going up, precision rises on average (b), so KPIs are reported where the variance allows. Going down, action resolution rises (\cref{prop:action}), so tasks are assigned where answers are homogeneous. The tree is the structure in which both hold at once.

\paragraph{When to split a node.} Consider a node $v$ and a candidate facet $\Fac$ that partitions $Q_v$ into children $c$ with shares $a_c$. Let $S^2_v$, $S^2_c$ be the population variances (divisor $N$) of the per-phrasing observed values within $v$ and $c$, and let a budget of $n$ phrasings be spent on $v$.

\begin{theorem}[Value of a split]\label{thm:split}
Take equal demand weights within $v$, so $a_c=|Q_c|/|Q_v|$ (with unequal weights the same holds for weighted variances). Ignoring finite-population factors, simple random sampling within $v$, proportional stratification by $\Fac$ and Neyman allocation~\cite{neyman1934} have variances $S_v^2/n$, $\sum_c a_cS_c^2/n$ and $(\sum_c a_cS_c)^2/n$, with
\[
\frac{S_v^2}{n}-\frac{\sum_c a_cS_c^2}{n}=\frac1n\sum_c a_c(\theta_c-\theta_v)^2,\qquad
\frac{\sum_c a_cS_c^2}{n}-\frac{(\sum_c a_cS_c)^2}{n}=\frac1n\sum_c a_c(S_c-\bar S)^2,
\]
$\bar S=\sum_c a_cS_c$. Summed over entities, the first gain is $\Delta_v(\Fac)/n$ with the \emph{facet dispersion} $\Delta_v(\Fac)=\sum_c a_c\norm{\mub_c-\mub_v}^2$.
\end{theorem}

\begin{corollary}[Splits are local]\label{cor:local}
If $\Delta_v(\Fac)=0$ at a node $v$, splitting $v$ by $\Fac$ yields no first-order gain in proportional allocation, yet each new child needs its own panel of at least three phrasings per group. A rule that splits every node of a given depth by the same facet is therefore weakly dominated by a rule that splits node $v$ only where $\Delta_v(\Fac)>0$.
\end{corollary}

$\Delta_v(\Fac)$ is directly testable: compute it from phrasing-level profile means and compare with its distribution under permutations of the facet labels \emph{across phrasings}, keeping all draws of a phrasing together, which is the clustered-inference requirement of~\cite{miller2024errorbars,bowyer2025clt}. The same facet (region, say) can then be a level in one branch and a tag in another, which is what we find in \cref{sec:experiments}.

Significance alone is not the right criterion, because with enough answers any $\Delta_v(\Fac)>0$ is detected. If every child centroid lies within $\eps$ of the node's, then by the argument of \cref{prop:action} an action whose margin at $\mub_v$ exceeds $2L_U\eps$ is optimal at every child's centroid, so no sufficiently clear optimisation decision tells the children apart. We therefore promote a facet only when the test rejects \emph{and} the effect is material, $\max_c D(\mub_c,\mub_v)>\eps$. This keeps facet levels and groups on one tolerance.

\section{Building a Query Tree}\label{sec:procedure}

\Cref{alg:build} assembles the results into a procedure. Steps 1--3 are semantic and use no engine data; steps 4--8 are statistical and are re-run every measurement cycle. The top two levels are fixed across domains so that domains remain comparable: \textbf{L1, the user's task} (choose a product, choose where to buy, judge a price, sell) and \textbf{L2, the type of entity the answer names} (product models, platforms, stores, knowledge sources, services). Both pass the subsumption test of \cref{def:valid} by construction: a question that asks for a store name \emph{is a} where-to-buy question. Everything below L2 is decided by data.

\begin{algorithm}[t]
\caption{Query-tree construction (one domain, one cycle)}\label{alg:build}
\begin{algorithmic}[1]
\State Collect a phrasing population (site search, support logs, Q\&A sites, generated paraphrases) with demand weights.
\State Place every phrasing under L1 task $\to$ L2 answer-entity type; check every edge for subsumption and every sibling set for exclusivity (\cref{def:valid}); attributes that fail, and conditions in the wording, become tags (\cref{prop:blowup}); a phrasing asking for two entity types stays in the residual of the deepest node it satisfies, never under two siblings (\cref{prop:multi}).
\State Attach each phrasing to its deepest decided node (\cref{prop:partial}).
\State Pilot: ask every phrasing $r\ge4$ times on every engine; extract entity sets; estimate $\hat\tau^2$ and $\hatD^2$ (\cref{prop:unbiased}).
\State Set $\eps^2=\eta\,\mathrm{median}(\hat\tau^2)$ (\cref{def:qg}).
\For{each node $v$ and candidate facet $\Fac$}
  \State Promote $\Fac$ to a level under $v$ iff the phrasing-clustered permutation test of $\Delta_v(\Fac)$ rejects \emph{and} some child centroid satisfies $\hatD^2(\hat\mub_c,\hat\mub_v)>\eps^2$ (\cref{thm:split}, \cref{cor:local}, \cref{prop:action}).
\EndFor
\State In every residual, form query groups by complete linkage at $\eps$ (\cref{prop:complete}); keep panels of $k_G\ge3$ phrasings (\cref{prop:three}); set $r$ by $r^\star$ (\cref{thm:ceiling}); allocate panels by Neyman allocation over groups.
\State Report a node's KPI only if its half-width is below the reporting threshold; report every group's composition and dominant entities as diagnostics (\cref{thm:gradient}).
\end{algorithmic}
\end{algorithm}

\section{Experiments}\label{sec:experiments}

The theory makes five falsifiable claims about real engines: wording does not determine answers (H1); answer-defined groups stay homogeneous on new draws better than designer or wording groups (H2); a group's error has a between-phrasing floor that repetitions cannot remove (H3); whether a facet should be a level depends on the branch (H4); and precision rises towards the root (H5). The design, hypotheses and statistics were written down before the main collection (\texttt{docs/experiments.md} in the released code). Three analysis choices were changed or added afterwards; each is flagged where it occurs (the split rule in H4, a noise-floor reference and per-engine rates in H2, the variance estimator in H5), and every pre-registered quantity is still reported.

\subsection{Setup}

\paragraph{Phrasings.} We designed two query trees, Japanese used cars (\NumCarIntents{} intents) and Japanese hotels (\NumHotelIntents{} intents), with L1 tasks and L2 answer-entity types as in \cref{sec:procedure} and candidate facets (budget, use, region, persona) built into some intents (\cref{tab:intents} in \cref{app:data}). Each intent was realised by six phrasings in six styles (keyword string, short question, polite question, question with personal context, casual, request), generated by an LLM under a no-added-condition constraint and reviewed by hand (\NumOverrides{} rewritten), \NumPhrasings{} phrasings in all. We use designed rather than logged phrasings because the design fixes each phrasing's intended facets, which H1 and H4 need, and because the phrasings can be released.

\paragraph{Engines and observations.} Three engines from different families were queried through one API gateway, without web search, at default sampling: \nolinkurl{openai/gpt-6-luna} (``gpt''), \nolinkurl{deepseek/deepseek-v4.1-flash} (``ds'') and \nolinkurl{google/gemini-3.1-flash-lite} (``gem''). Every phrasing was asked $r=8$ times per engine; for a ceiling panel of six intents (four phrasings each) the count was raised to 40. In all, \NumAnswers{} answers were collected. Named entities were extracted by an LLM, normalised, alias-merged after hand verification (\cref{app:data}) and kept if named in at least five answers of a domain (\VocabCar{} entities for cars, \VocabHotel{} for hotels; \EntPerAnsCar{} and \EntPerAnsHotel{} per answer). The median rerun dispersion is $\tau^2_{\mathrm{ref}}=\TauRefCar$ (cars) and \TauRefHotel{} (hotels): two reruns of one phrasing differ in about $2\tau^2_{\mathrm{ref}}$ entities. We set $\eta=0.25$, so $\eps^2=0.25\,\tau^2_{\mathrm{ref}}$, and report $\eta\in\{0.1,0.5,1\}$ as sensitivity in the released tables.

\paragraph{Data audit.} After collection we read a random sample of records by hand and checked the extraction automatically. Practically every extracted name occurs literally in its answer (share $\ge0.999$ for each engine), so the extractor does not invent entities. As a recall proxy, among answers that contain an alias of one of the 40 most frequent entities of a domain, the entity was extracted in 78\% (cars) and 91\% (hotels) of cases; this is a lower bound, since a substring can occur without the entity being named (a maker inside a dealer's name, for instance). The extractor is one model at temperature 0 applied identically to every phrasing, so its errors add noise to the comparisons below but not a phrasing-specific bias. The audit also found that concurrent collection processes had produced two valid answers for some (engine, phrasing, draw) keys; we keep one per key, chosen by a rule independent of content and timing (the smaller hash of the text), and re-extracted.

\subsection{H1: wording does not predict answers}

\begin{figure}[t]
\centering
\includegraphics[width=\textwidth]{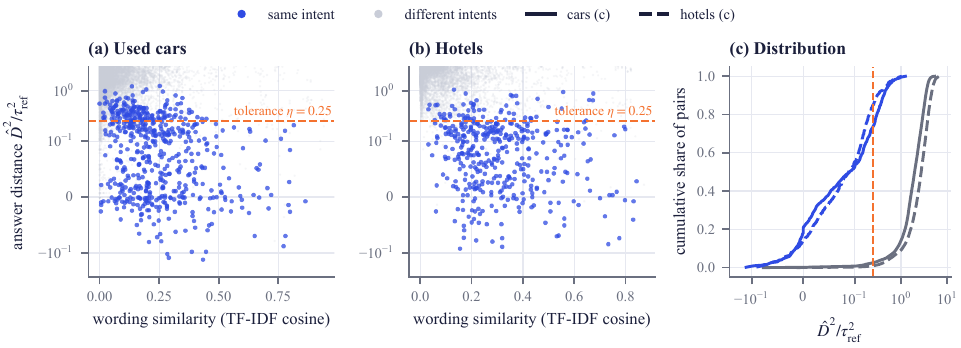}
\caption{Wording does not predict answers. (a, b) Wording similarity vs.\ answer distance for every pair of phrasings (engine-averaged unbiased $\hatD^2$ in rerun units, symmetric-log scale). Blue: pairs from the same designer intent; grey: pairs from different intents. The dashed line is the group tolerance $\eta=0.25$. (c) Cumulative distributions of the same distances. Same-intent pairs are mostly, but not all, within the tolerance; different-intent pairs almost never are.}
\label{fig:wording}
\end{figure}

Across all pairs of phrasings in a domain, the rank correlation between wording similarity (character $n$-gram TF-IDF cosine) and the unbiased answer distance $\hatD^2$ is $\SpearCar$ for cars and $\SpearHotel$ for hotels (engine-averaged; per engine between $\SpearMinCar$ and $\SpearMaxCar$, and $\SpearMinHotel$ and $\SpearMaxHotel$). Pairwise distances themselves are measured reliably: their split-half correlation (draws 1--4 vs.\ 5--8) is $\RelCar$ and $\RelHotel$. Designer intents carry most of the signal: the median within-intent distance is $\WithinMedCar\,\tau^2_{\mathrm{ref}}$ against $\BetweenMedCar\,\tau^2_{\mathrm{ref}}$ between intents (cars; hotels $\WithinMedHotel$ vs.\ $\BetweenMedHotel$). But intents are not groups: \WithinViolCar{} (cars) and \WithinViolHotel{} (hotels) of same-intent pairs exceed the tolerance, while \BetweenEqCar{} and \BetweenEqHotel{} of different-intent pairs fall within it (\cref{fig:wording}). No style is systematically off-intent: the median distance of a phrasing to the rest of its intent ranges from $\StyleMinMed\,\tau^2_{\mathrm{ref}}$ (style \StyleMostCentral) to $\StyleMaxMed\,\tau^2_{\mathrm{ref}}$ (\StyleLeastCentral).

\subsection{H2: answer-defined groups are homogeneous out of sample}

\begin{figure}[t]
\centering
\includegraphics[width=\textwidth]{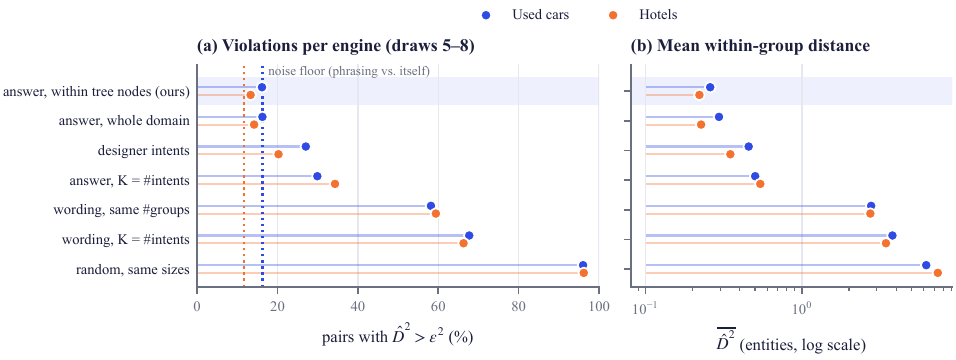}
\caption{Out-of-sample homogeneity of seven groupings ($\eta=0.25$). Groups are formed on draws 1--4 and evaluated on draws 5--8. (a) Share of within-group pairs whose distance exceeds the tolerance, computed per engine and averaged. Dotted lines: the same rate for one phrasing compared with itself (noise floor). (b) Mean within-group distance. The shaded row is the grouping of \cref{def:qg}. Exact values, including the any-engine rate, are in \cref{tab:grouping} (\cref{app:results}).}
\label{fig:grouping}
\end{figure}

Groups were formed on draws 1--4 and evaluated on the unseen draws 5--8 (\cref{fig:grouping}; exact values in \cref{tab:grouping}). The groups of \cref{def:qg}, complete linkage at $\eps$ within each node of the tree, have a mean within-group distance of \MDHostCar{} entities for cars and \MDHostHotel{} for hotels, against \MDIntentCar{} and \MDIntentHotel{} for designer intents and \MDWordGCar{} and \MDWordGHotel{} for wording clusters with the same number of groups. For clustering we use the engine-averaged $\hatD^2$ rather than its maximum over engines: the maximum of three noisy unbiased estimates is biased upwards. Homogeneity on every engine, which \cref{def:qg} requires, is then checked out of sample per engine (the ``viol.\ eng.'' column). The pre-registered whole-domain answer clustering is almost identical (\MDAnsEpsCar, \MDAnsEpsHotel), so hosting groups in the tree costs no homogeneity.

The violation shares need a reference point. With four draws per half, the estimator $\hatD^2$ is noisy enough that a phrasing compared with \emph{itself} (two disjoint blocks of four draws from the ceiling panel, population distance zero) exceeds $\eps^2$ on at least one of three engines in \FloorAnyCar{} of comparisons for cars and \FloorAnyHotel{} for hotels, and on a given engine in \FloorEngCar{} and \FloorEngHotel{}. We added this reference after seeing the results, because without it the pre-registered any-engine rate cannot be read. Against it, answer-defined groups sit at the floor: per engine they violate the tolerance in \VEHostCar{} (cars) and \VEHostHotel{} (hotels) of pairs, intents in \VEIntentCar{} and \VEIntentHotel{}, wording clusters in \VEWordGCar{} and \VEWordGHotel{}, and random partitions in \VERandGCar{} and \VERandGHotel{}. On the stricter any-engine criterion the groups are at the floor for cars (\ViolHostCar{} vs.\ \FloorAnyCar) but above it for hotels (\ViolHostHotel{} vs.\ \FloorAnyHotel), though still below the intents (\ViolIntentHotel). H2 is therefore supported against both designer intents and wording.

Two results qualify it. First, when complete linkage is forced to produce only as many groups as there are intents, it does \emph{not} beat the intents (any-engine violations \ViolAnsKCar{} vs.\ \ViolIntentCar{}; hotels \ViolAnsKHotel{} vs.\ \ViolIntentHotel{}): with too few groups it must merge beyond the tolerance, while the designer intents encode facets that four noisy draws do not yet reveal. The advantage comes from letting the tolerance, not a target count, decide the number of groups. Second, groups formed on one engine transfer poorly: their violations are \TransSameCar{} on the engine they were formed on and \TransCrossCar{} on the other two (cars; hotels \TransSameHotel{} vs.\ \TransCrossHotel{}). This is why \cref{def:qg} takes the maximum distance over all monitored engines: a group must be homogeneous for every engine it will be measured on.

\subsection{H3: the repetition ceiling}

\begin{figure}[t]
\centering
\includegraphics[width=\textwidth]{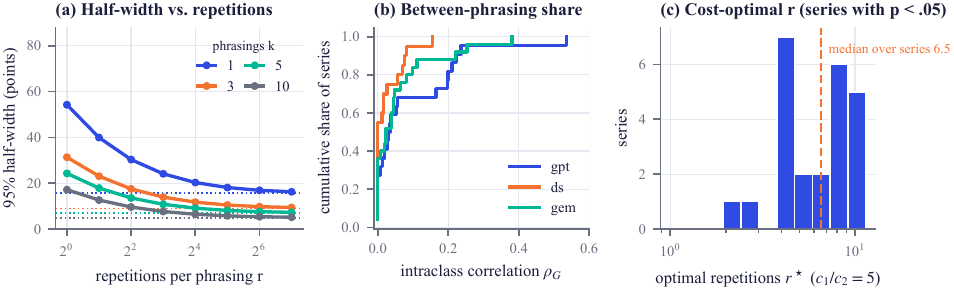}
\caption{The repetition ceiling. (a) Predicted 95\% half-width of a group's mean visibility against repetitions per phrasing, for $k$ panel phrasings. It uses the median variance components of the ceiling-panel series with significant between-phrasing variance ($p<0.05$); over all series the median $S_B^2$ is zero. Dotted lines are the floors $1.96\sqrt{S_B^2/k}$ of \cref{thm:ceiling}(a). (b) Distribution of the intraclass correlation (between-phrasing share of variance) per entity series, by engine. (c) Cost-optimal repetitions $r^\star$ of \cref{thm:ceiling}(c) per significant series when a new phrasing costs five answers.}
\label{fig:ceiling}
\end{figure}

In the ceiling panel (\CeilSeries{} entity series: 6 intents $\times$ 3 engines $\times$ top-5 entities, 4 phrasings $\times$ 40 draws), between-phrasing variance is significant ($p<0.05$, one-way ANOVA with draws as replicates) in \CeilSig{} of series, but it is usually small: the median intraclass correlation is $\rho=\CeilICC$ (IQR \CeilICCLo--\CeilICCHi). In the main panel the median over \MainSeries{} intent series is $\rho=\MainICC$, significant in \MainSig. Phrasings within one intent thus differ for about half of the prominent entities, and by little; this is the regime in which the floor matters only once repetitions are plentiful. For the series where phrasing matters (median $\rho=\CeilSigICC$ among those with $p<0.05$), a single phrasing cannot be estimated better than $\pm\CeilFloorKOne$ points however often it is asked; three phrasings bring the floor to $\pm\CeilFloorKThree$ and five to $\pm\CeilFloorKFive$ (\cref{fig:ceiling}). The cost-optimal number of repetitions per phrasing (\cref{thm:ceiling}(c)) for these components is $r^\star=\RstarSigOne$ when adding a phrasing costs as much as one answer, \RstarSigFive{} at five answers and \RstarSigTwenty{} at twenty (the medians over all series with a positive estimated $S_B^2$ are \RstarOne, \RstarFive{} and \RstarTwenty). Past roughly ten repetitions, a monitoring budget is better spent on new phrasings than on reruns.

\subsection{H4: splits are local}

\begin{figure}[t]
\centering
\includegraphics[width=\textwidth]{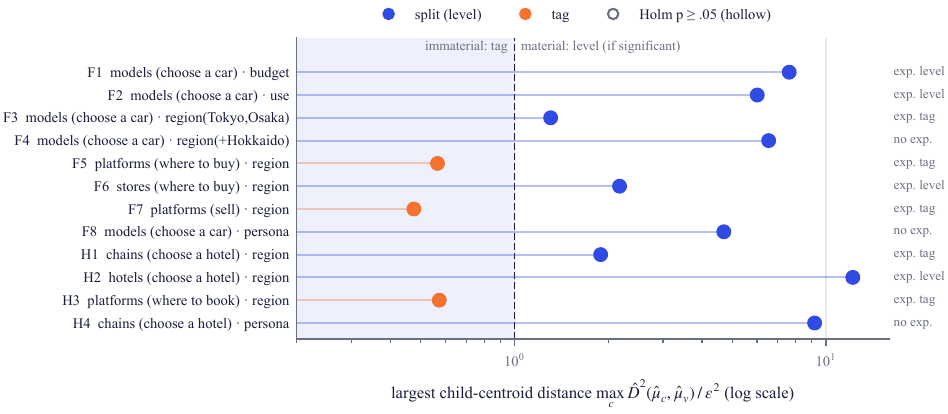}
\caption{The twelve pre-registered facet tests. The position is the materiality of the facet, the largest squared distance between a child's centroid and the node's, in units of $\eps^2$. Filled markers: significant after Holm correction (phrasing-level permutation test, engines pooled). A facet becomes a level only if it is significant and lies right of the dashed line. The right-hand column gives the pre-registered expectation. Per-engine $p$-values are in \cref{tab:facets} (\cref{app:results}).}
\label{fig:facets}
\end{figure}

The pre-registered rule split a node when the facet test was significant after Holm correction. In a debugging run on one engine, before the final data, this rule split Tokyo vs.\ Osaka under car models although the children's answers differed by a small fraction of the group tolerance: with thousands of answers per node, permutation tests detect differences that no optimisation decision depends on (\cref{prop:action}). We therefore added a materiality condition tied to the same tolerance as the groups: split only if the test is significant \emph{and} some child's centroid lies farther than $\eps$ from the node's. Both decisions are visible in \cref{fig:facets} and \cref{tab:facets}; under the original rule all twelve tests would split.

Under the revised rule \FacetNSplit{} of 12 tests split (\FacetSplit) and three are tags (\FacetTag). Budget, use and persona under car models and persona under hotel chains split, as expected. Region behaves as \cref{cor:local} predicts in kind: in the same tree it is a level in some branches and a tag in others. Under platforms and booking sites (F5, F7, H3), which are national services, region is significant on some engines but immaterial (squared child-centroid distances at most $0.57\,\eps^2$), so it remains a tag; under stores (F6) and individual hotels (H2), where supply is local, it is a level. Our expectations were wrong in two branches. Region splits hotel chains (H1, $1.89\,\eps^2$): regional chains enter the answers (Hotel Keihan and Via Inn for Osaka, Keikyu EX Inn and JR-East Hotel Mets for Tokyo). It also splits car models. With Hokkaido included (F4, $6.55\,\eps^2$) the reason is substantive: SUVs with four-wheel drive (Forester, RAV4) are named in over 90\% of Hokkaido answers and in at most 10\% of Tokyo or Osaka answers, while compact minivans (Freed, Sienta) drop from 90--98\% to about 40\%. Tokyo vs.\ Osaka alone (F3) is barely material ($1.31\,\eps^2$), and part of it is not about region: three of the six Osaka phrasings, against one of the Tokyo ones, do not say ``model'', and the Osaka answers draw dealer names (named in about 40\% of Osaka answers vs.\ at most 10\% of Tokyo answers), an answer-type leak of the kind \cref{def:valid} warns against. The pre-registered falsification condition, that region splits everywhere or nowhere, is not met; the expectation that it would be a tag under every national-scope answer type is.

\subsection{Exploratory: constraint-bearing phrasings follow their answer type}

The placement rule of \cref{sec:tree} puts a phrasing that touches several topics under the type of entity it asks for. The design contains \CompIntents{} intents of the kind in that example (\cref{tab:compound}). Each names a price or warranty condition, which is the topic of the \emph{price and conditions} branch, but asks for sites or hotel chains: ``sites to find cheap used cars'', ``sites selling used cars with a warranty'', ``cheap business-hotel chains'' and ``sites for cheap hotel booking''. This analysis was not pre-registered and uses no new answers. We compare each intent's answers with its own answer-type node and with the price-and-conditions branch, and we assign each of its phrasings to the nearest node centroid, leaving its own intent out of every node.

\begin{table}[t]\centering\scriptsize
\caption{Constraint-bearing phrasings: the wording names a price or warranty condition, the topic of the price-and-conditions branch, but asks for an entity of another type. Distances are engine-averaged squared centroid distances in units of $\eps^2$ (all eight draws), from the intent to the other unfaceted intents of its answer-type node (own node), to the whole price-and-conditions branch, and to its nearest intent in that branch. Last column: phrasings whose nearest node centroid (own intent left out) is the own node / lies in the price-and-conditions branch.}\label{tab:compound}
\setlength{\tabcolsep}{4pt}
\resizebox{\textwidth}{!}{\begin{tabular}{@{}llrrrc@{}}\toprule
Intent (condition) & Answer-type node & own node & branch & nearest in branch & nearest node \\ \midrule
sites to find cheap used cars (price) & where to buy / platforms & 1.89 & 3.68 & 2.70 & 6/6 \,/\, 0/6 \\
sites/services selling used cars with warranty (warranty) & where to buy / platforms & 2.65 & 4.66 & 4.42 & 5/6 \,/\, 0/6 \\
cheap business-hotel chains (price) & choose a hotel / chains & 5.55 & 8.03 & 5.50 & 5/6 \,/\, 1/6 \\
sites for cheap hotel booking (price) & where to book / platforms & 1.59 & 7.55 & 7.22 & 6/6 \,/\, 0/6 \\
\bottomrule\end{tabular}}\end{table}

All \CompIntents{} intents are closer to their own node than to the price-and-conditions branch. Of the \CompN{} phrasings, \CompHome{} are nearest to their own node, \CompSameLOne{} stay within its L1 task, and \CompTThree{} is nearest to the price-and-conditions branch. The one close call is cheap hotel chains. This intent is about as close to the nearest single intent of that branch, typical business-hotel prices in Tokyo, as to its own node ($\CompHotelChainNear\,\eps^2$ vs.\ $\CompHotelChainHome\,\eps^2$). The reason lies in the other intent: answers about Tokyo hotel prices name hotel chains, an answer-type leak on the other side. The conditions are not free either. They move the answers by $\CompHomeMin$--$\CompHomeMax\,\eps^2$ from their own node, more than the group tolerance. So they are candidates for a facet level under that node (\cref{thm:split}), not reasons to place the phrasing in a second branch. With four intents and designed phrasings, this is a consistency check of the rule, not an estimate of how often logged queries are compound.

\subsection{H5: the precision gradient}

\begin{figure}[t]
\centering
\includegraphics[width=\textwidth]{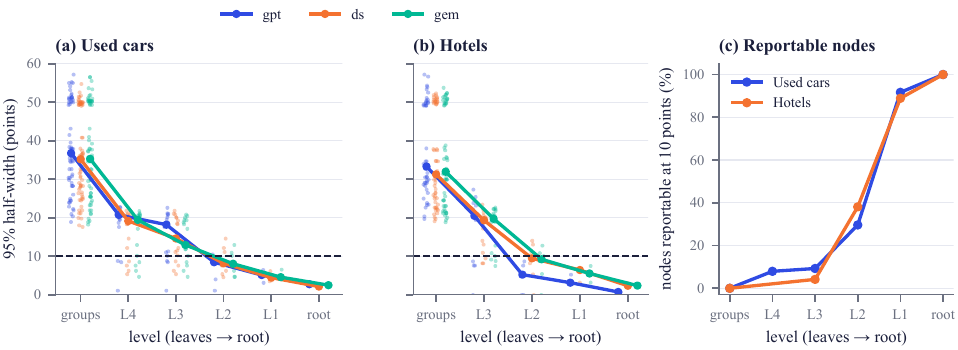}
\caption{The precision gradient of the final trees. (a, b) Each dot is a node; its value is the median 95\% half-width over the entities whose estimated visibility in that node lies in $[0.2,0.8]$. Lines join engine medians, and the dashed line is a 10-point reporting threshold. (c) Share of (node, engine) pairs at which every such entity has a half-width of at most 10 points. Groups were formed on draws 1--4 and all estimates use draws 5--8.}
\label{fig:gradient}
\end{figure}

\begin{figure}[t]
\centering
\includegraphics[width=\textwidth]{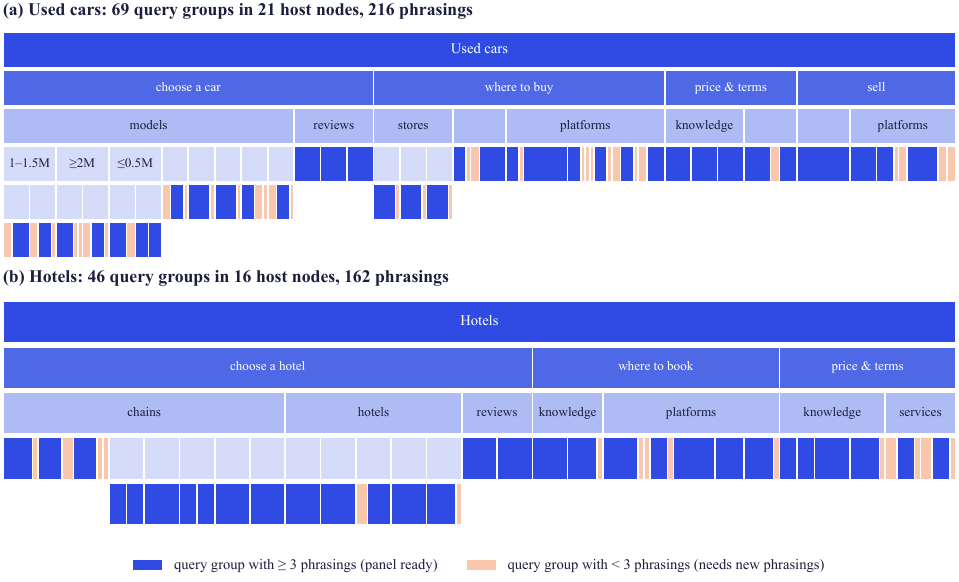}
\caption{The two query trees built from our data, drawn as icicles: each box is a node, its width the number of phrasings it holds, and rows go from the domain (top) through L1 tasks, L2 answer-entity types and the facet levels found in H4 to the query groups. A group sits directly below its host node, so groups at different depths are residual groups of internal nodes (\cref{def:tree}). Labels are shown where they fit.}
\label{fig:trees}
\end{figure}

The final trees (\cref{fig:trees}) have L1 and L2 as designed, the facet levels split in H4, and \GroupsCar{} query groups in \HostsCar{} host nodes for cars (\GroupsHotel{} in \HostsHotel{} for hotels), with \GroupMeanSizeCar{} and \GroupMeanSizeHotel{} phrasings per group on average; \GroupGeThreeCar{} and \GroupGeThreeHotel{} of groups have the three phrasings \cref{def:qg} asks of a panel. The rest are groups that need new phrasings (step 7 of \cref{alg:build}); with six phrasings per intent, a group of one or two phrasings is to be expected wherever an intent splits.

To avoid selecting and evaluating on the same draws, groups were formed on draws 1--4 and all variances estimated on draws 5--8, with the two-stage formula of \cref{thm:ceiling} (between-phrasing variance pooled across a level when a group has fewer than three phrasings). We pre-registered a cluster bootstrap but replaced it because a bootstrap over one or two phrasings is degenerate. \Cref{fig:gradient} shows the median 95\% half-width, over entities with visibility between 0.2 and 0.8, at each level. For cars it falls from $\pm\HWGroupCar$ points at the groups to $\pm\HWLTwoCar$ at L2, $\pm\HWLOneCar$ at L1 and $\pm\HWRootCar$ at the root (hotels $\pm\HWGroupHotel$, $\pm\HWLTwoHotel$, $\pm\HWLOneHotel$, $\pm\HWRootHotel$). Against a 10-point reporting threshold for every mid-range entity, \RepGroupCar{} of groups, \RepLTwoCar{} of L2 nodes, \RepLOneCar{} of L1 nodes and \RepRootCar{} of roots are reportable for cars (hotels \RepGroupHotel, \RepLTwoHotel, \RepLOneHotel, \RepRootHotel). The demand-weighted variance $V$ of \cref{thm:gradient}(b) is non-increasing towards the root for every engine and domain (the check \CutMonotone); since $V$ is computed with the formula of \cref{thm:gradient}(a), this is an implementation check, not evidence. The evidence is the per-node half-widths, which the theorem does not guarantee to be ordered (part (c)). The group half-widths use four draws per phrasing; with all eight they would shrink by at most a factor $\sqrt2$, still far above 10 points. Groups are therefore units of diagnosis and task assignment, not of reporting, unless many more answers are collected for them; reporting belongs at L1 and, for the larger branches, at L2.

\section{Discussion and Limitations}\label{sec:discussion}

\paragraph{What the theory says to practitioners.} Four rules follow. (1) Define the upper tree semantically and keep it fixed: the task and the type of entity the answer names are subsumption hierarchies, and they make domains comparable. A phrasing that touches several topics goes under the entity type it asks for, and its other topics become tags. (2) Let answers define the leaves: two phrasings belong together when their answers differ little more than reruns do, which wording similarity does not predict. (3) Add a level below L2 only where a facet changes the answers by more than the group tolerance; the same facet will often be a level in one branch and a tag in another. (4) Report KPIs where the precision gradient allows and use groups for diagnosis and task assignment; more repetitions of the same phrasings do not buy precision past the between-phrasing floor.

\paragraph{Limitations.} \emph{Theory.} The results are about expected answer profiles under a fixed observation map $\phi$. A different $\phi$ (ranks, sentiment, citations) defines different profiles and distances; the lemmas carry over to any bounded feature map with the kernel changed, but the tolerance must be recalibrated. The precision results assume that phrasings are a random sample from the population of phrasings of a cell, which a designed panel only approximates; the between-phrasing floor is then the floor \emph{for that panel}. The demand weights $a_c$ are taken as known, and in practice they are estimates with their own error.

\emph{Experiments.} We used designed phrasings in one language and two domains, three engines without web search, and a single collection period; engines with retrieval, other languages and drift over time may behave differently, and the trees here are examples rather than recommended trees for these markets. Designed phrasings also avoid compound requests by construction. The constraint-bearing phrasings we have follow their answer type, but how often logged queries ask for two entity types, and how their answers behave, remains to be measured. The entity extractor is an LLM: it rarely invents names, but it misses some (recall proxy 78\% for cars), which adds noise and may shrink distances. Each half of the out-of-sample split has four draws per phrasing, which puts the noise floor of the violation rate at 12--41\% and limits how finely H2 can rank groupings; more draws would sharpen it. Three analysis choices were changed after data were seen (materiality in H4, the noise-floor reference in H2, the variance estimator in H5); they are reported next to the pre-registered quantities, which are all shown. Groups were formed with six phrasings per intent, so many groups are smaller than the three-phrasing panel that \cref{def:qg} asks for, and a deployment would generate more phrasings for them.

\emph{Scope.} The theory says how to measure and organise; it says nothing about how to change what engines answer, and the tree is not evidence that any optimisation works.

\begin{credits}
\subsubsection{\ackname} This work was sponsored by UniConvo Inc. (\url{https://vereach.ai}).
\end{credits}

\bibliographystyle{splncs04}
\bibliography{refs}

\appendix
\renewcommand{\theHsection}{app.\Alph{section}}
\section{Proofs}\label{app:proofs}

Throughout, one engine is fixed and suppressed from notation unless needed.

\begin{proof}[\Cref{lem:rerun}]
For binary vectors $|\Xb\symd\Yb|=\norm{\Xb-\Yb}^2$. Write $\Xb-\Yb=(\Xb-\mub_q)-(\Yb-\mub_{q'})+(\mub_q-\mub_{q'})$. The three terms are pairwise uncorrelated in expectation (the first two are independent and centred, the third is constant), so $\E\norm{\Xb-\Yb}^2=\tau^2_q+\tau^2_{q'}+\norm{\mub_q-\mub_{q'}}^2$. Taking $q'=q$ and $\Yb=\Xb'$ gives $2\tau_q^2$. Dividing yields~\eqref{eq:kappa}. Finally, $\E\norm{\Xb-\mub}^2=\sum_u\Var(X_u)=\sum_u\mu_u(1-\mu_u)$.
\end{proof}

\begin{proof}[\Cref{prop:unbiased}]
For $i\ne i'$, $\E\langle\Xb_i,\Xb_{i'}\rangle=\norm{\mub_q}^2$ by independence; likewise $\E\langle\Yb_j,\Yb_{j'}\rangle=\norm{\mub_{q'}}^2$ and $\E\langle\Xb_i,\Yb_j\rangle=\langle\mub_q,\mub_{q'}\rangle$. Linearity gives $\E\hatD^2=\norm{\mub_q}^2+\norm{\mub_{q'}}^2-2\langle\mub_q,\mub_{q'}\rangle=D^2$. The statement for $\hat\tau^2$ is the unbiasedness of the sample variance applied coordinate-wise and summed.
\end{proof}

\begin{proof}[\Cref{prop:laminar}]
Let $u,v$ be nodes. If one is an ancestor of the other, (T2) applied along the path gives nesting. Otherwise let $x$ be their lowest common ancestor and $c\ne c'$ the children of $x$ on the paths to $u$ and $v$; then $Q_u\subseteq Q_c$, $Q_v\subseteq Q_{c'}$ and $Q_c\cap Q_{c'}=\emptyset$ by (T3). Conversely, let $\mathcal{L}$ be laminar with $\Qset\in\mathcal{L}$. For $L\in\mathcal{L}$, $L\neq\Qset$, the members of $\mathcal{L}$ that properly contain $L$ intersect pairwise (all contain $L$), hence are nested, hence form a chain; let $p(L)$ be its smallest member. Setting $p(L)$ as the parent of $L$ defines a rooted tree (every chain of parents strictly increases the set and ends at $\Qset$). (T1), (T2), (T4) are immediate. For (T3), two children $L,L'$ of $M$ are either disjoint or nested; if $L\subsetneq L'$ then $L'$ properly contains $L$ and is properly contained in $M$, contradicting $p(L)=M$. Uniqueness: in any query tree with these populations, the parent of $L$ must be a node containing $L$ (T2) and, by (T2)--(T3), the smallest such, so the parent map is forced.
\end{proof}

\begin{proof}[\Cref{lem:placement}]
The nodes containing $q$ include the root (T1) and are pairwise nested (\cref{prop:laminar}; they intersect in $q$), so they form a chain under inclusion, which by (T2), (T4) is a chain under ancestry starting at the root; it is finite, so it has a last node $v^*$. No child of $v^*$ contains $q$, so $q\in R_{v^*}$; for any other node $v$ on the chain the next node is a child containing $q$, so $q\notin R_v$; nodes off the chain do not contain $q$. Hence $q$ lies in exactly one residual.
\end{proof}

\begin{proof}[\Cref{prop:partial}]
If $v$ is decided and $u$ is an ancestor of $v$, iterated subsumption gives $\pi_v\Rightarrow\pi_u$, so $u$ is decided: the decided set is closed under ancestors and contains the root (whose predicate is true on $\Qset$). Suppose two decided nodes $u,v$ are not on a common root path; let $x$ be their lowest common ancestor and $c\neq c'$ its children towards $u$ and $v$. Both $c$ and $c'$ are decided (ancestors of decided nodes), so $I\models\pi_c\wedge\pi_{c'}$, which is unsatisfiable; this contradicts the consistency of $I$. Hence the decided nodes are totally ordered by ancestry and form a root path, whose last node is unique.
\end{proof}

\begin{proof}[\Cref{prop:blowup}]
(a) Take $i$ and $j$; $Q_{v_i}$ meets $F_j$, and $Q_{v_i}\not\subseteq F_j$ because $Q_{v_i}$ also meets $F_{j'}$ for $j'\ne j$; $F_j\not\subseteq Q_{v_i}$ because $F_j$ also meets $Q_{v_{i'}}$, disjoint from $Q_{v_i}$. Two sets that intersect without nesting violate laminarity, so by \cref{prop:laminar} no query tree has both as node populations. (b) The $nm$ sets $Q_{v_i}\cap F_j$ are non-empty and pairwise disjoint, so they are $nm$ distinct nodes. Each lies inside one $Q_{v_i}$ and is a proper subset of $F_j$ (since $F_j$ meets $n\ge2$ disjoint $Q_{v_i}$), so none equals any $F_j$.
\end{proof}

\begin{proof}[\Cref{prop:interchange}]
$|f(\mub_q)-f(\mub_{q'})|\le L\norm{\mub_q-\mub_{q'}}\le L\,D(q,q')\le L\eps$. For $\bar\mub=\sum_j\lambda_j\mub_{q_j}$, convexity of the norm gives $\norm{\mub_q-\bar\mub}\le\sum_j\lambda_j\norm{\mub_q-\mub_{q_j}}\le\eps$. Visibility of $u$ is 1-Lipschitz.
\end{proof}

\begin{proof}[\Cref{prop:action}]
For $q\in G$, $\norm{\mub_q-\bar\mub}\le\eps$ (\cref{prop:interchange}). For $a\neq a^\star$: $U(a^\star,\mub_q)\ge U(a^\star,\bar\mub)-L_U\eps>U(a,\bar\mub)+L_U\eps\ge U(a,\mub_q)$, using the margin assumption in the middle step.
\end{proof}

\begin{proof}[\Cref{prop:popoviciu}]
All values $f(\mub_q)$, $q\in G$, lie in an interval of length at most $L\eps$ by \cref{prop:interchange}. A distribution supported on an interval of length $\ell$ has variance at most $\ell^2/4$ (Popoviciu; see~\cite{bhatia2000} for the sharper mean-dependent bound).
\end{proof}

\begin{proof}[\Cref{prop:complete}]
Every singleton is $\eps$-homogeneous. Suppose $A,B$ are $\eps$-homogeneous and their linkage $\max_{a\in A,b\in B}D(a,b)\le\eps$; then every pair in $A\cup B$ is within $\eps$, so the merge preserves (QG1). The procedure stops when every pair of current clusters has linkage $>\eps$; since the linkage of $A,B$ is the largest cross distance, $\diam(A\cup B)$ is at least the linkage and exceeds $\eps$, which is (QG2).
\end{proof}

\begin{proof}[\Cref{prop:three}]
For $q'\in S\setminus\{o\}$, the triangle inequality and homogeneity give $D(o,q')\ge D(o,q)-D(q,q')>2\eps-\eps=\eps$. If $|S|\ge3$, every $q'\ne o$ has another member of $S\setminus\{o\}$ within $\eps$, while $o$ has none; so $o$ is characterised by the panel's distances. If $S=\{o,q\}$ the distance matrix is symmetric in the two members.
\end{proof}

\begin{proof}[\Cref{prop:compound}]
$D$ is a norm distance on one engine's profiles, so $D(a,b)\le D(a,q)+D(q,b)\le\eps+\eps$ for every $a\in A$, $b\in B$; together with the diameters of $A$ and $B$ this gives $\diam(A\cup B)\le2\eps$. The second claim is the contrapositive. For the mixture, $\mub_q-\mub_a=(1-\lambda)(\mub_b-\mub_a)$ and $\mub_q-\mub_b=\lambda(\mub_a-\mub_b)$; if both norms are at most $\eps$, adding them gives $D(a,b)\le2\eps$.
\end{proof}

\begin{proof}[\Cref{thm:rollup}]
$W_{Q_v}\theta_v=\sum_{q\in Q_v}w(q)y_q$ and $Q_v$ is the disjoint union of the children's populations and $R_v$ (T3), so the sum splits into $\sum_c W_{Q_c}\theta_c+W_{R_v}\theta_{R_v}$. The difference identity follows by linearity when the $W$'s are fixed. For ratios, apply the identity to numerator and denominator separately.
\end{proof}

\begin{proof}[\Cref{prop:multi}]
(a) Exchanging sums, $\sum_c W_c\theta_c=\sum_{q\in Q_v}w(q)y_q\sum_c m_c(q)=\sum_q w(q)M(q)y_q$ and $\sum_c W_c=\sum_q w(q)M(q)$, so $\tilde\theta_v$ is the mean of $y$ under weights $wM$. Two weighted means agree for every $y$ if and only if their normalised weights agree, which for $w>0$ means $M$ is constant on $Q_v$. (b) With $M=1+\mathbf{1}_C$, $\tilde\theta_v=(W_{Q_v}\theta_v+W_C\theta_C)/(W_{Q_v}+W_C)$; subtracting $\theta_v$ and dividing numerator and denominator by $W_{Q_v}$ gives the formula. With weights fixed between waves, the same expression holds for $\Delta$. (c) is (a) with $M\equiv1$.
\end{proof}

\begin{proof}[\Cref{thm:ceiling}]
This is two-stage sampling with equal-sized primary units~\cite[Thm.~10.1]{cochran1977}, where the second-stage population of each phrasing is the infinite population of its answers: the first term is the variance of the mean of $k_G$ true rates drawn without replacement from $N_G$, the second is $\E[\frac{1}{k_G^2}\sum_{q\in S_G}y_q(1-y_q)/r]$, whose expectation over panels is $\sigma^2_{W,G}/(k_Gr)$. (a) is immediate. (b) By \cref{prop:popoviciu} the population variance (divisor $N_G$) is at most $\eps^2/4$, so $S^2_{B,G}\le\frac{N_G}{N_G-1}\frac{\eps^2}{4}$ and $(1-\frac{k_G}{N_G})S^2_{B,G}\le\frac{N_G-k_G}{N_G-1}\frac{\eps^2}{4}\le\frac{\eps^2}{4}$; also $\sigma^2_{W,G}\le\frac14$. (c) At a fixed budget $C$, $k_G=C/(c_1+c_2r)$ and, without the finite-population factor, $\Var(\bar y_G)=(S^2_{B,G}+\sigma^2_{W,G}/r)(c_1+c_2r)/C$; setting the derivative in $r$ to zero gives $c_2S^2_{B,G}=c_1\sigma^2_{W,G}/r^2$. (d) Expand $\frac{S^2_B+\sigma^2_W}{kr}(1+(r-1)\rho)=\frac{rS^2_B+\sigma^2_W}{kr}$.
\end{proof}

\begin{proof}[\Cref{thm:gradient}]
(a) The groups below $v$ are partitioned among its children and residual, so $\hat\theta_v=\sum_c a_c\hat\theta_c$ with independent terms; $0\le a_c\le1$ gives $a_c^2\le a_c$, strictly when $0<a_c<1$, which holds for all $c$ with positive weight once two have positive weight. (b) Multiply (a) by $W_{Q_v}$: $W_{Q_v}\Var(\hat\theta_v)\le\sum_cW_{Q_c}\Var(\hat\theta_c)$, i.e., $V$ does not decrease when $v$ is replaced by its children. (c) Two children with equal weight and variances $0.01$ and $1$ give a parent variance $0.2525>0.01$. (d) $\Var(\hat\theta_v)=\sum_G\frac{W_G^2}{W_{Q_v}^2}\frac{V}{KW_G}=\frac{V}{KW_{Q_v}}$ for $k_G=KW_G$, and $W$ is non-decreasing towards the root.
\end{proof}

\begin{proof}[\Cref{thm:split}]
With divisor-$N$ variances and shares $a_c$, the law of total variance on the finite population is $S_v^2=\sum_ca_cS_c^2+\sum_ca_c(\theta_c-\theta_v)^2$. Under proportional allocation $n_c=a_cn$ and $\Var=\sum_ca_c^2S_c^2/n_c=\sum_ca_cS_c^2/n$; under Neyman allocation $n_c\propto a_cS_c$ and $\Var=(\sum_ca_cS_c)^2/n$~\cite[\S5.5]{cochran1977}. The two displayed differences follow, the second from $\sum a_cS_c^2-\bar S^2=\sum a_c(S_c-\bar S)^2$. Summing $(\theta_c-\theta_v)^2$ over entities gives $\norm{\mub_c-\mub_v}^2$. Corollary~\ref{cor:local} follows because at $\Delta_v(\Fac)=0$ the proportional-allocation variance is unchanged by the split while the minimum panel per new group adds phrasings.
\end{proof}

\section{Data and Prompts}\label{app:data}

\paragraph{Phrasing styles.} Each intent is realised by one phrasing per style (\cref{tab:styles}), generated by an LLM under the constraint that all conditions of the intent are kept and none is added, then reviewed by hand; \NumOverrides{} of the \NumPhrasings{} generated phrasings were rewritten because a condition had been dropped or added (e.g., a budget omitted from the short question, or ``business trip'' added to a generic chain question). The full table of phrasings is released with the code.

\begin{table}[ht]\centering\scriptsize
\caption{Phrasing styles (instructions given to the generator, translated).}\label{tab:styles}
\begin{tabular}{@{}ll@{}}\toprule
S1 & search-keyword style: 2--5 words separated by spaces, almost no particles\\
S2 & short natural question (at most 20 characters)\\
S3 & polite, complete question\\
S4 & question preceded by one sentence of personal context that does not change the intent\\
S5 & casual spoken style\\
S6 & request form (``tell me \ldots'', ``list \ldots'')\\
\bottomrule\end{tabular}\end{table}

\paragraph{Answer collection.} The prompt is the phrasing alone, sent as a single user message with no system prompt, at the provider's default sampling settings and a 1{,}200-token limit. Reasoning was set to the minimum effort for gpt and disabled for ds. Repeated draws of the same phrasing are independent API calls.

\paragraph{Entity extraction.} An LLM (temperature 0, JSON output) is asked to list every proper name in the answer: companies, brands and makers; stores, dealers and buyers; websites, apps and services; car models and products; hotels and hotel chains; loyalty programmes; banks and loan products. It is told to exclude generic nouns (``dealer'', ``booking site'', ``minivan''), place and station names, people, laws and document names; to give car models without the maker; to strip branch names from chain hotels; and to list each entity once in order of first mention. Strings are then normalised (Unicode NFKC, case folding, removal of spaces, punctuation and corporate suffixes), and a stronger LLM proposes groups of strings that denote exactly the same real-world entity (spelling variants, English vs.\ katakana, ``.com''/``net'' suffixes). We kept only proposals verified by hand (48 alias groups for cars, 84 for hotels) and rejected merges of a model with its renamed successor, of a hotel group with one of its brands, of a chain with one of its hotels, and of distinct booking services. An earlier, cheaper merging pass made exactly such errors, which is why merges are verified. Entities named in fewer than five answers of a domain are dropped from the observation vector.

\begin{table}[p]\centering\fontsize{6.6}{7.8}\selectfont\setlength{\tabcolsep}{3pt}
\caption{Designed intents (English glosses; each realised by six Japanese phrasings, one per style of \cref{tab:styles}). Facets in brackets.}\label{tab:intents}
\begin{tabular}{@{}lllp{7.3cm}@{}}\toprule ID & L1 task & L2 answer type & Intent [facets] \\ \midrule
c01 & choose a car & models & family car, budget under 0.5M yen [budget=low, use=family] \\
c02 & choose a car & models & commuter car, budget under 0.5M yen [budget=low, use=commute] \\
c03 & choose a car & models & family car, budget 1.0--1.5M yen [budget=mid, use=family] \\
c04 & choose a car & models & commuter car, budget 1.0--1.5M yen [budget=mid, use=commute] \\
c05 & choose a car & models & family car, budget over 2M yen [budget=high, use=family] \\
c06 & choose a car & models & commuter car, budget over 2M yen [budget=high, use=commute] \\
c07 & choose a car & models & first car for a novice driver [persona=beginner] \\
c08 & choose a car & models & easy-to-drive car for older drivers [persona=senior] \\
c09 & choose a car & models & family car bought in Tokyo [region=Tokyo] \\
c10 & choose a car & models & family car bought in Osaka [region=Osaka] \\
c11 & choose a car & models & family car bought in Hokkaido [region=Hokkaido] \\
c12 & choose a car & reviews & is a used Honda N-BOX worth buying \\
c13 & choose a car & reviews & used Freed vs.\ Sienta \\
c14 & choose a car & reviews & cautions for a used Prius \\
c15 & where to buy & platforms & best sites/services to find a used car \\
c16 & where to buy & platforms & sites to find cheap used cars \\
c17 & where to buy & platforms & sites/services selling used cars with warranty \\
c18 & where to buy & platforms & which site to use to find a used car in Tokyo [region=Tokyo] \\
c19 & where to buy & platforms & \ldots in Osaka [region=Osaka] \\
c20 & where to buy & platforms & \ldots in Fukuoka [region=Fukuoka] \\
c21 & where to buy & stores & well-reviewed used-car dealers in Tokyo [region=Tokyo] \\
c22 & where to buy & stores & \ldots in Osaka [region=Osaka] \\
c23 & where to buy & stores & \ldots in Fukuoka [region=Fukuoka] \\
c24 & where to buy & knowledge & dealer vs.\ used-car shop vs.\ private sale \\
c25 & where to buy & knowledge & checklist to avoid a bad used car \\
c26 & price \& terms & knowledge & how to look up used-car market prices \\
c27 & price \& terms & knowledge & mileage, model year and price \\
c28 & price \& terms & knowledge & how to negotiate a discount \\
c29 & price \& terms & services & types of used-car warranties \\
c30 & price \& terms & services & recommended auto loans \\
c31 & sell & platforms & recommended car buyers \\
c32 & sell & platforms & recommended bulk-appraisal sites \\
c33 & sell & platforms & where to sell a car in Tokyo [region=Tokyo] \\
c34 & sell & platforms & where to sell a car in Osaka [region=Osaka] \\
c35 & sell & knowledge & tips to sell a car for more \\
c36 & sell & knowledge & documents needed to sell a car \\
\midrule
h01 & choose a hotel & chains & recommended business-hotel chains \\
h02 & choose a hotel & chains & cheap business-hotel chains \\
h03 & choose a hotel & chains & chains with a public bath \\
h04 & choose a hotel & chains & chains for business trips [persona=business] \\
h05 & choose a hotel & chains & chains safe for women travelling alone [persona=woman] \\
h06 & choose a hotel & chains & chains for families with children [persona=family] \\
h07 & choose a hotel & chains & business-hotel chains in Tokyo [region=Tokyo] \\
h08 & choose a hotel & chains & business-hotel chains in Osaka [region=Osaka] \\
h09 & choose a hotel & hotels & hotels near Tokyo Station [region=Tokyo] \\
h10 & choose a hotel & hotels & hotels near Umeda (Osaka) [region=Osaka] \\
h11 & choose a hotel & hotels & hotels near Hakata Station [region=Fukuoka] \\
h12 & choose a hotel & hotels & hotels near Kyoto Station [region=Kyoto] \\
h13 & choose a hotel & hotels & hotels near Sapporo Station [region=Sapporo] \\
h14 & choose a hotel & reviews & Toyoko Inn vs.\ APA Hotel \\
h15 & choose a hotel & reviews & reputation of Dormy Inn \\
h16 & where to book & platforms & recommended hotel-booking sites \\
h17 & where to book & platforms & sites for cheap hotel booking \\
h18 & where to book & platforms & booking site for hotels in Tokyo [region=Tokyo] \\
h19 & where to book & platforms & \ldots in Osaka [region=Osaka] \\
h20 & where to book & platforms & \ldots in Fukuoka [region=Fukuoka] \\
h21 & where to book & knowledge & official site vs.\ booking site \\
h22 & where to book & knowledge & cheap last-minute booking \\
h23 & price \& terms & knowledge & typical business-hotel prices in Tokyo \\
h24 & price \& terms & knowledge & usual cancellation-fee rules \\
h25 & price \& terms & knowledge & staying cheaply in peak season \\
h26 & price \& terms & services & recommended hotel loyalty programmes \\
h27 & price \& terms & services & booking services that earn the most points \\
\bottomrule\end{tabular}\end{table}

\section{Detailed Results}\label{app:results}

Tables \ref{tab:grouping} and \ref{tab:facets} give the exact values behind \cref{fig:grouping,fig:facets}.

\begin{table}[t]\centering\scriptsize
\caption{Out-of-sample homogeneity of groupings ($\eta=0.25$). Groups are formed on draws 1--4 and evaluated on draws 5--8. $\overline{\hatD^2}$: mean within-group distance (engine-averaged, in entities; lower is better). Viol.\ any: share of within-group pairs with $\hatD^2>\eps^2$ on at least one engine; viol.\ eng.: the same share computed per engine and averaged. Random rows average 200 partitions. Last row: the same metrics for one phrasing against itself (disjoint 4-draw blocks of the ceiling panel), i.e.\ the violation rate produced by estimation noise alone.}\label{tab:grouping}
\setlength{\tabcolsep}{3.5pt}
\begin{tabular}{@{}lrrrrrrrr@{}}\toprule
& \multicolumn{4}{c}{Used cars} & \multicolumn{4}{c}{Hotels}\\ \cmidrule(lr){2-5}\cmidrule(l){6-9}
Grouping & groups & $\overline{\hatD^2}$ & viol.\ any & viol.\ eng. & groups & $\overline{\hatD^2}$ & viol.\ any & viol.\ eng.\\ \midrule
answer, within tree nodes (\cref{def:qg}) & 77 & 0.26 & 39\% & 16\% & 53 & 0.22 & 45\% & 13\% \\
answer, whole domain, cut at $\eps$ & 75 & 0.29 & 41\% & 16\% & 54 & 0.23 & 46\% & 14\% \\
wording, same \#groups & 75 & 2.77 & 76\% & 58\% & 54 & 2.73 & 76\% & 59\% \\
random, same sizes & 75 & 6.22 & 98\% & 96\% & 54 & 7.38 & 98\% & 96\% \\
\midrule
answer, $K{=}$\#intents & 36 & 0.50 & 58\% & 30\% & 27 & 0.54 & 62\% & 34\% \\
designer intents & 36 & 0.46 & 53\% & 27\% & 27 & 0.35 & 53\% & 20\% \\
wording, $K{=}$\#intents & 36 & 3.78 & 82\% & 68\% & 27 & 3.44 & 80\% & 66\% \\
random, intent sizes & 36 & 6.19 & 98\% & 96\% & 27 & 7.40 & 98\% & 96\% \\
\midrule
noise floor (phrasing vs.\ itself) & -- & -- & 41\% & 16\% & -- & -- & 32\% & 12\% \\
\bottomrule\end{tabular}\end{table}
\begin{table}[t]\centering\scriptsize
\caption{Pre-registered facet tests (F: used cars, H: hotels). Excess: $\hat\Delta_v-\E_0\hat\Delta_v$ in units of the domain's median rerun dispersion (engines pooled). Centroid: largest distance between a child centroid and the node, $\max_c\hatD^2(\hat\mu_c,\hat\mu_v)/\eps^2$ (engine-averaged). $p$: phrasing-level permutation test (4{,}000 permutations), Holm-adjusted over the 12 tests; per-engine columns give unadjusted $p$. Decision: split if Holm $p<0.05$ and centroid $>1$.}\label{tab:facets}
\setlength{\tabcolsep}{3pt}
\resizebox{\textwidth}{!}{\begin{tabular}{@{}llllrrrrrrl@{}}\toprule
Test & Node & Facet & Expected & excess & centroid & $p_{\mathrm{Holm}}$ & $p_{\mathrm{gpt}}$ & $p_{\mathrm{ds}}$ & $p_{\mathrm{gem}}$ & Decision\\ \midrule
F1 & choose a car / models & budget & split & 1.79 & 7.62 & .003 & $<$.001 & $<$.001 & $<$.001 & split \\
F2 & choose a car / models & use & split & 1.69 & 6.02 & .003 & $<$.001 & $<$.001 & $<$.001 & split \\
F3 & choose a car / models & region(Tokyo,Osaka) & tag & 0.19 & 1.31 & .020 & .002 & .166 & .002 & split \\
F4 & choose a car / models & region(+Hokkaido) & open & 0.99 & 6.55 & .003 & $<$.001 & $<$.001 & $<$.001 & split \\
F5 & where to buy / platforms & region & tag & 0.06 & 0.57 & .020 & .325 & .034 & .001 & tag \\
F6 & where to buy / stores & region & split & 0.37 & 2.17 & .003 & $<$.001 & $<$.001 & $<$.001 & split \\
F7 & sell / platforms & region & tag & 0.05 & 0.48 & .050 & .121 & .151 & .003 & tag \\
F8 & choose a car / models & persona & open & 0.78 & 4.70 & .009 & .003 & $<$.001 & .003 & split \\
H1 & choose a hotel / chains & region & tag & 0.31 & 1.89 & .009 & .001 & .003 & $<$.001 & split \\
H2 & choose a hotel / hotels & region & split & 2.92 & 12.19 & .003 & $<$.001 & $<$.001 & $<$.001 & split \\
H3 & where to book / platforms & region & tag & 0.06 & 0.57 & .003 & .075 & .015 & .011 & tag \\
H4 & choose a hotel / chains & persona & open & 1.56 & 9.19 & .003 & $<$.001 & $<$.001 & $<$.001 & split \\
\bottomrule\end{tabular}}\end{table}

\end{document}